\documentclass[aps,reprint,twocolumn,superscriptaddress,citeautoscript,showpacs,amsmath,amssymb,floatfix,prl]{revtex4-2}

\usepackage{graphicx}
\usepackage[usenames,dvipsnames]{xcolor}
\usepackage{epstopdf}
\usepackage{amsmath,amsthm,amssymb}
\usepackage{latexsym}
\usepackage{bm}
\usepackage{dcolumn}
\usepackage{braket}
\usepackage[normalem]{ulem}
\usepackage{times}
\usepackage{hyperref}

\newcommand{\AT}[1]{\textcolor{black}{ #1 }}
\newcommand{\corrcolor}{black}
\DeclareRobustCommand{\corr}[1]{\textcolor{\corrcolor}{#1}}
\newenvironment{corrblock}{\color{\corrcolor}}{}

\begin{document}
\bibliographystyle{apsrev4-2}

\title{Colossal pressure-induced softening in ScF$_3$ explained by entropic elasticity of empty perovskites}

\author{I. A. Zaliznyak}
\email[Contact author: ]{zaliznyak@bnl.gov}
\affiliation {Condensed Matter Physics and Materials Science Division, Brookhaven National Laboratory, Upton, NY 11973, USA}
\author{A. V. Tkachenko}
\email[Contact author: ]{oleksiyt@bnl.gov}
\affiliation{Center for Functional Nanomaterials, Brookhaven National Laboratory, Upton, New York 11973, USA}

\date{\today}

\begin{abstract}
Cubic scandium fluoride contracts on heating and softens under compression. The softening is stronger at lower temperatures and increases with pressure until the cubic structure collapses. We show how the Coulomb floppy network (CFN) theory of empty perovskites explains these behaviors. Coulomb repulsion holds a network of stiff scandium--fluorine bonds under tension. Heating increases transverse fluorine motion, shortening the distance between neighboring scandium ions. Compression reduces the Coulomb tension that counteracts this contraction, driving the cubic phase towards its stability limit. Near the instability, a small pressure increment produces a large volume change. The theory quantitatively describes the published structural and thermomechanical data, including the measured isotherms, and accounts for the exceptionally large softening.
\end{abstract}

\maketitle

Most solids stiffen under compression: their bulk modulus $B$ increases with pressure $P$, typically with a slope $B' = \partial B/\partial P$ close to 4. In contrast, some open-framework materials with negative thermal expansion (NTE) soften under pressure~\cite{Pantea_PRB2006,FangDovePhillips_PRB2014,Fang_JPCM2014,Hancock_ChemMater2015,Dove_RepProgPhys2016,Marinkovic_FrontMater2021}. Cubic ScF$_3$~\cite{Greve_JACS2010} is an extreme case: Birch--Murnaghan (BM) fits to the neutron diffraction isotherms of Wei \emph{et~al.}~\cite{Wei_etal_Dove_PRL2020} give $B'_{BM} = -52(3)$ at 240~K and $-216(21)$ at 55~K. Both the magnitude of the softening and its pronounced increase on cooling have proved difficult to reproduce in simulations~\cite{Wei_etal_Dove_PRL2020,Stoppelman_JChemPhys2023} and remain to be explained quantitatively.

\begin{figure}[t!]
\includegraphics[width=1.\columnwidth]{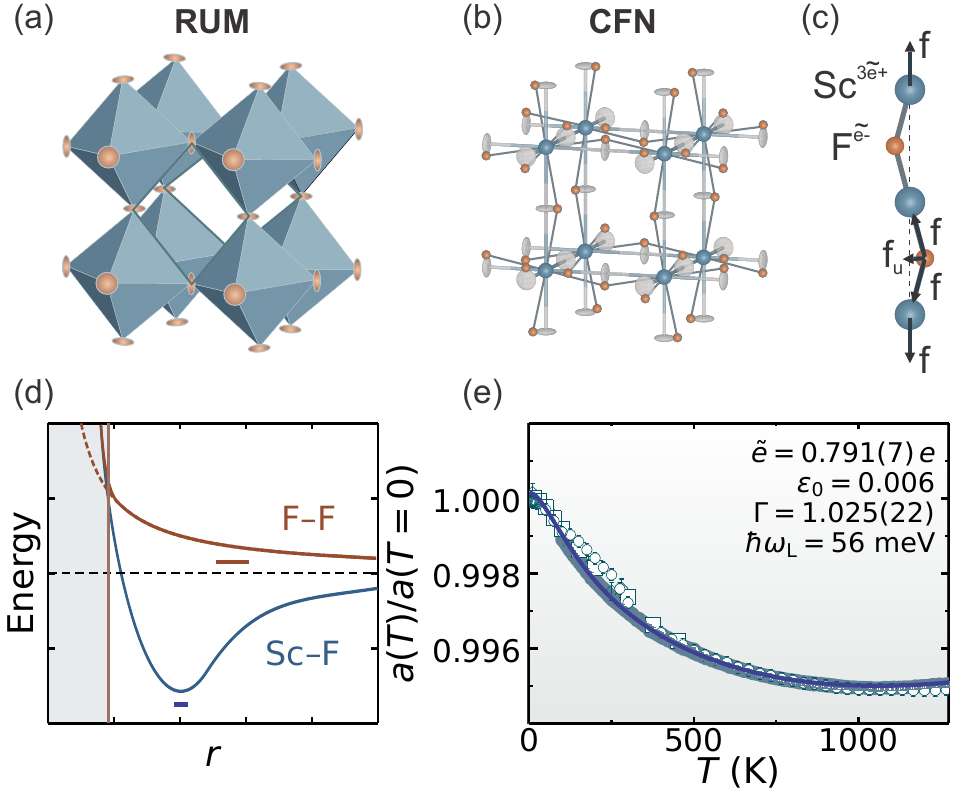} 
\caption{Transverse motion, bond tension, and thermal expansion in cubic ScF$_3$. (a) RUM tilts of corner-sharing ScF$_6$ octahedra. The ellipsoids show the anisotropic thermal displacements of F. (b) In the CFN, transverse F motion is constrained by the stiff Sc--F bonds. (c) The bond tension $f$ from the net Coulomb repulsion of non-nearest-neighbor ions balances the entropic elasticity of the network and provides the transverse restoring force $f_u$ on the displaced F ion. (d) Schematic nearest-neighbor Sc--F (blue) and F--F (brown) potentials. Shading marks the hard-core region, and the horizontal bars indicate the thermal spread of the corresponding interionic distances~\cite{Wendt_2019}. (e) Lattice parameter at ambient pressure. Open squares (NPDF) and open circles (NOMAD) are from Wendt \emph{et~al.}~\cite{Wendt_2019}. Diamonds and filled circles are from Greve \emph{et~al.}~\cite{Greve_JACS2010}. The NOMAD and Greve x-ray data were rescaled using measurements at overlapping temperatures. The line shows the CFN fit with $B=60$~GPa, $\epsilon_0=0.006$, and $\hbar\omega_{\mathrm{L}}=56$~meV fixed. Parentheses give $3\sigma$ uncertainties.}
\label{Fig:structure_NTE}
\vspace{-2mm}
\end{figure}

The tension or ``guitar-string'' effect has long been used to explain NTE in open-framework materials~\cite{Sleight_AnnuRev1998, SimonVarma_PRL2001,HeCvetkovicVarma_PRB2010}, although this explanation leaves the microscopic origin of the tension unspecified. In ScF$_3$, transverse motion of the bridging F ions increases on heating, bringing neighboring Sc ions closer together even as the Sc--F bonds expand~\cite{Hu_JACS2016,Wendt_2019,BodineWilkinson_APLMater2023} [Fig.~\ref{Fig:structure_NTE}(a),(b)]. The same transverse motion has been proposed to account for pressure-induced softening within rigid-unit-mode (RUM) models~\cite{FangDovePhillips_PRB2014,Wei_etal_Dove_PRL2020}. These models emphasize coordinated tilts of nearly rigid ScF$_6$ octahedra and rely on bond-angle stiffness to stabilize the framework, without invoking Sc--F bond tension~\cite{Dove_PRB2020,Dove_APLMater2023,Wei_etal_Dove_PRL2020}. On the other hand, neutron total scattering shows that F--F correlations weaken rapidly on heating, inconsistent with rigid octahedra~\cite{Wendt_2019}. The RUM-based simulations of Wei \emph{et~al.}~\cite{Wei_etal_Dove_PRL2020} give $B'_{BM} \approx -30$, much smaller in magnitude than the experimental values at low temperatures. A microscopic account of the connection between NTE and pressure-induced softening requires identifying the source of the bond tension and how it changes under compression.

The Coulomb floppy network (CFN) theory of empty perovskites~\cite{Wendt_2019,TkachenkoZaliznyak_PRB2021} traces the bond tension to the net Coulomb repulsion between ions beyond nearest neighbors. This repulsion tends to expand the under-constrained network of stiff Sc--F bonds, and the resulting tension provides a restoring force for transverse motion of the bridging F ions [Fig.~\ref{Fig:structure_NTE}(c)]. Applied pressure counteracts the repulsion and reduces the bond tension, enhancing the same transverse fluctuations that contract the lattice on heating. Their contribution to the compressibility grows rapidly near the stability limit of the cubic phase, which shifts to lower pressures on cooling. Here we show that the CFN theory describes the measured isotherms, the transverse fluorine displacements, and the floppy-phonon spectrum. It accounts for the large softening with parameters consistent with the ambient-pressure lattice expansion and the bond stiffness calculated by density functional theory (DFT).

The CFN theory distinguishes the nearest-neighbor bonds from the interactions between more distant ions~\cite{Wendt_2019,TkachenkoZaliznyak_PRB2021}. In ScF$_3$, the nearest-neighbor Sc--F interaction combines Coulomb attraction, covalency, and hard-core repulsion in a single stiff bond potential $V_b(r_b)$. We approximate this potential by a harmonic spring over the narrow range of bond lengths sampled near its minimum, indicated by the bar in Fig.~\ref{Fig:structure_NTE}(d). In the stiff-bond limit, the six Sc--F bond-length constraints per unit cell leave six of the twelve displacement coordinates free, corresponding to transverse F motion~\cite{Thorpe_JNonCrystSol1983,Alexander_PhysRep1998}. Beyond the Sc--F bonds, the interactions are Coulomb interactions between the effective ionic charges, supplemented by short-range steric repulsion between neighboring F ions that limits their transverse displacements. With the strong nearest-neighbor Coulomb attraction included in $V_b$, the remaining Coulomb interaction is net repulsive and puts the network under tension.

To leading order, the half-lattice spacing $r=a/2$, the mean Sc--F bond length $r_b$, and the mean-squared transverse F displacement $\langle u^2\rangle$ obey the geometric constraint
\begin{equation}
r^2-r_b^2+\langle u^2\rangle=0,
\label{eq:constr}
\end{equation}
so that increasing $\langle u^2\rangle$ shortens the lattice at fixed bond length. Under compression, bond shortening and increased transverse fluctuations both contribute to the lattice strain. Eq.~\eqref{eq:constr} implies that, to leading order in strain, their contributions to the isothermal compressibility add~\cite{TkachenkoZaliznyak_PRB2021},
\begin{equation}
\label{eq:B}
B^{-1}=-\frac{1}{V_0}\frac{\partial V}{\partial P}=B_b^{-1}+B_u^{-1},
\quad
B=\frac{B_uB_b}{B_u+B_b},
\end{equation}
where $B_b$ is the bond modulus and $B_u$ is the entropic modulus associated with transverse fluctuations. The two moduli combine like resistances in parallel, so $B$ tends to zero as $B_u$ tends to zero even when $B_b$ remains nearly constant.

The Hamiltonian for transverse motion in the constant-pressure equilibrium partition function is~\cite{TkachenkoZaliznyak_PRB2021,SM_CFN_softening}
\begin{equation}
\label{eq:Hperp}
\begin{split}
\hat H_{\perp} &= 3N\!\left[\frac{(6-M)\tilde e^2}{r} + 2V_b(r_b)\right] + 8N r^3 P\\
&\quad + \sum_{n,\nu} \frac{{\bm p}_{n\nu}^2}{2m_F}
+ \frac{\tilde e^2}{2r^3}
\sum_{n,n',\nu,\nu'}
{\bm u}_{n\nu}\!\cdot\!\widehat{\bm G}_{nn',\nu\nu'}\!\cdot\!{\bm u}_{n'\nu'} .
\end{split}
\end{equation}
Here $N$ is the number of unit cells, $V=8Nr^3$ is the crystal volume, $3\tilde e$ and $-\tilde e$ are the effective charges of Sc and F ($\tilde e \approx 0.8e$), and $M \simeq 2.98$ is the Madelung constant. The vectors ${\bm u}_{n\nu}$ and ${\bm p}_{n\nu}$ are the transverse displacement and momentum of the F ion (mass $m_F$) on the link along $\nu=x,y,z$ in cell $n$, and $\widehat{\bm G}$ is the dipole-interaction tensor~\cite{TkachenkoZaliznyak_PRB2021}. In Eq.~\eqref{eq:constr}, $\langle u^2\rangle\equiv\langle{\bm u}_{n\nu}^2\rangle$.

The short-range F--F repulsion enters the partition function $Z$ through step functions that enforce $(u^\mu_{n\nu})^2<u_0^2$ for each transverse component $\mu\ne\nu$, with $u_0\simeq 1$~\AA. In the saddle-point approximation to the constrained free energy $F=-k_BT\ln Z$, the steric bound adds a temperature-dependent transverse spring constant $\kappa_T\simeq 2k_BT/u_0^2$ to the effective Hamiltonian in Eq.~\eqref{eq:Hperp}~\cite{TkachenkoZaliznyak_PRB2021,SM_CFN_softening}. This stiffness contributes the positive term $\chi T/P_0$ to the dimensionless gap parameter that determines the stability of the cubic phase
\begin{equation}
\label{eq:eps}
\epsilon(T,P)=\epsilon_0+\frac{\chi T+\tilde P-P}{P_0},
\qquad
\chi=\frac{k_B}{4ru_0^2} .
\end{equation}
Here $r_0$ is the bond length without displacements, and $P_0 = \tilde e^2/(8r_0^4) \approx 11$~GPa is the Coulomb pressure scale. The phonon pressure of the transverse and longitudinal modes is
\begin{equation}
\label{eq:Ptilde_main}
\tilde P \approx \frac{3k_BT}{V_0}
\left[D_2\!\left(\frac{\hbar\omega_+}{k_BT}\right)
+ 2\Gamma\Phi\!\left(\frac{\hbar\omega_{\mathrm{L}}}{k_BT}\right)\right],
\end{equation}
where $V_0 = (2r_0)^3$, $D_2(x) = (2/x^2)\int_0^x t^2 (e^t-1)^{-1} dt$, $\Phi(x) = x/(e^x-1)$, and $\Gamma$ is the Gr\"uneisen parameter of the longitudinal modes~\cite{TkachenkoZaliznyak_PRB2021,SM_CFN_softening}. Here $\omega_{\mathrm{L}}$, denoted $\omega_{hard}$ in Ref.~\cite{TkachenkoZaliznyak_PRB2021}, is the effective Einstein frequency for the longitudinal phonons, with $\hbar\omega_{\mathrm{L}}\approx 56$~meV. The transverse cutoff frequency $\omega_+$ is defined below. The phonon pressure stretches the Sc--F bonds~\cite{TkachenkoZaliznyak_PRB2021,Agne_2022}, and the predicted bond expansion can be compared with measurements made independently of the lattice constant. Applied pressure lowers the transverse restoring force. On heating, the steric term raises the pressure required to close the transverse phonon gap. The cubic phase loses stability at $\epsilon=0$, which gives $P_c(T)=\epsilon_0 P_0+\chi T+\tilde P$. The small $\epsilon_0 = 0.006$ places ScF$_3$ close to this stability limit at zero temperature, already at ambient pressure~\cite{Handunkanda_PRB2015,Occhialini_FrontiersChem2018}.

\begin{figure}[t!]
\includegraphics[width=1.\columnwidth]{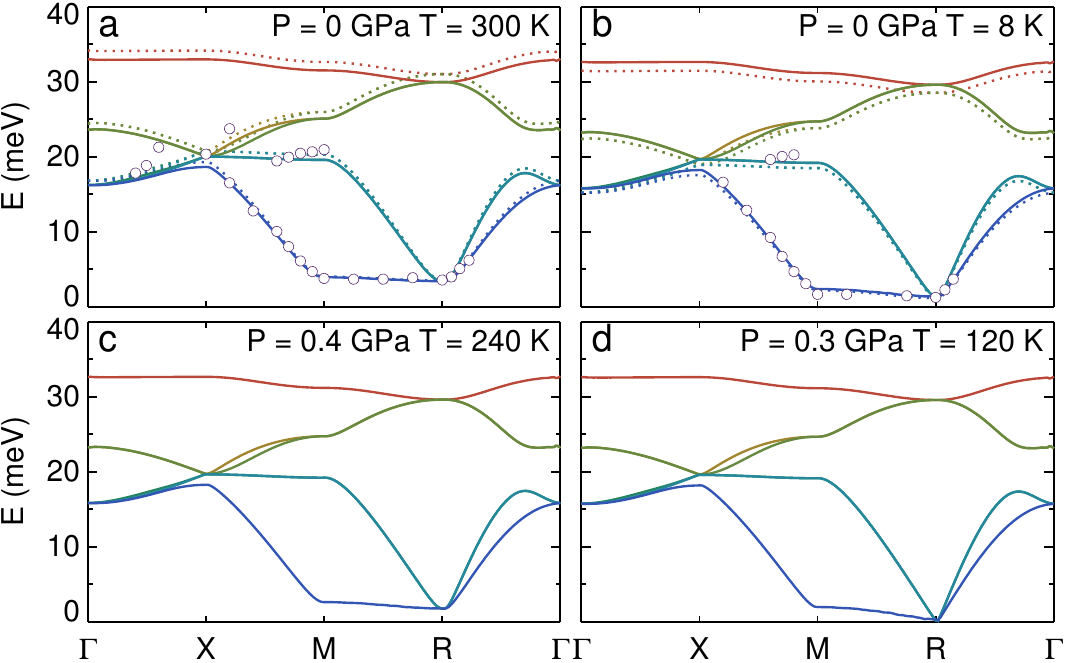} 
\caption{Transverse (floppy) phonons of the F ions in ScF$_3$. (a), (b) Calculated spectra at 300~K and 8~K, respectively, compared with the x-ray measurements of Handunkanda \emph{et~al.}~\cite{Handunkanda_PRB2015} (symbols). The dotted lines show the best fits to the data at each temperature. The solid lines in all panels are calculated with the average parameters of the two fits. (c), (d) Calculated spectra for two $(P,T)$ pairs within the range of the measurements of Wei \emph{et~al.}~\cite{Wei_etal_Dove_PRL2020}. The gap at R closes as $P$ approaches $P_c(T)$.}
\label{Fig:ScF3phonons}
\vspace{-2mm}
\end{figure}

Diagonalizing the dipole-interaction tensor gives the transverse floppy phonon spectrum~\cite{TkachenkoZaliznyak_PRB2021}
\begin{equation}
\label{eq:dispersion}
\hbar\omega_{\bm q}^{(\sigma)}=\hbar\omega_0
\sqrt{\epsilon(T,P)+\gamma_{\bm q}^{(\sigma)}-\gamma_{\min}}
\ge \hbar\omega_0\sqrt{\epsilon},
\end{equation}
where $\omega_0=\tilde e/(r^{3/2}\!\sqrt{m_F})$, $\gamma_{\bm q}^{(\sigma)}$ are the eigenvalues of $\widehat{\bm G}$, and $\epsilon_0 = 6-M+\gamma_{\min}$ in Eq.~\eqref{eq:eps}: the gap, $\hbar\omega_0\sqrt{\epsilon}$, closes at the instability. The lowest branch disperses steeply across the M--R line of the Brillouin zone and only weakly along it,
\begin{equation}
\omega^2=\omega_0^2
\!\left[
\epsilon+
\frac{3\lambda_+(aq_\perp)^2}{4\pi}
+2\lambda_- \sin^2\!\!\left(\frac{q_\parallel a}{2}\right)
\right],
\label{12}
\end{equation}
with $q_\perp$ and $q_\parallel$ measured across and along the line from the $R$ point. The large ratio of $\lambda_+ = 4.3$ to $\lambda_- = 0.005$ leaves an extended set of low-energy modes in which neighboring octahedra rotate and distort (the rotating breathing modes of Ref.~\cite{TkachenkoZaliznyak_PRB2021}); Fig.~\ref{Fig:ScF3phonons} compares the spectrum with the x-ray measurements of Ref.~\cite{Handunkanda_PRB2015} and shows how the gap closes as $P$ approaches $P_c(T)$. Thermal expansion and compressibility probe this spectrum differently. All transverse modes contribute to the $\langle u^2\rangle$ that shortens the lattice on heating. Compressibility probes how these fluctuations increase with pressure at fixed temperature. For a thermally populated soft mode, the mean-squared amplitude is proportional to $T/\omega^2$, and its sensitivity to a shift in $\omega^2$ is proportional to $T/\omega^4$. Hence, as the gap closes, the softest modes near the M--R line dominate the pressure response. This is why a crystal can show NTE over a broad temperature range but colossal softening only near its stability limit.

\begin{figure}[t!]
\includegraphics[width=1.\columnwidth]{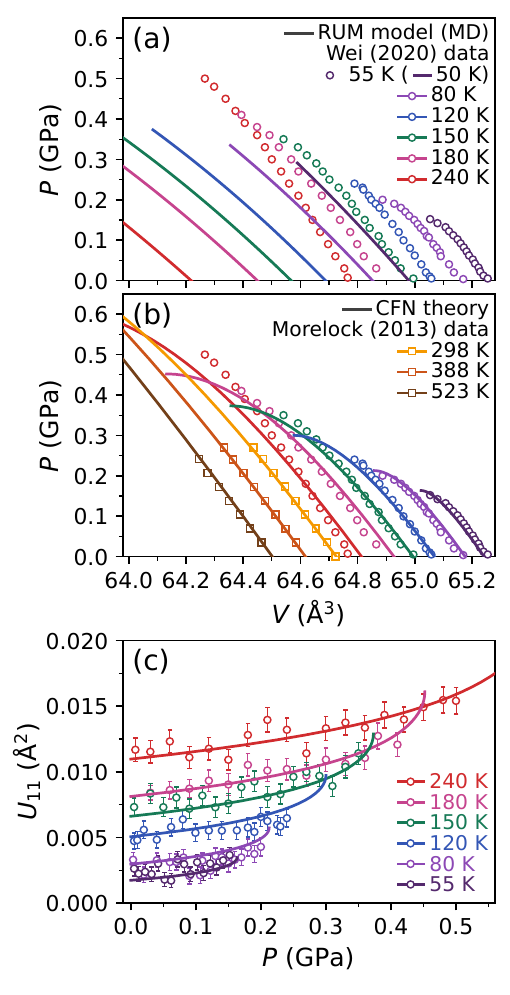}
\caption{Equation-of-state isotherms and fluorine transverse atomic displacements of cubic ScF$_3$. Circles show data of Wei \emph{et~al.}~\cite{Wei_etal_Dove_PRL2020}, and squares show data of Morelock \emph{et~al.}~\cite{Morelock_JAP2013} with volumes divided by 0.9976. (a) Measured isotherms (symbols) and predictions from molecular dynamics of the RUM model~\cite{Wei_etal_Dove_PRL2020} (lines show Birch-Murnaghan (BM) fits interpolating RUM MD at the corresponding temperatures, with the 50~K simulation for the 55~K data). (b) Measured isotherms and the CFN theory, Eq.~\eqref{eq:eos} (lines), with the parameters of the global fit (excluding the 240~K isotherm), $\tilde e = 0.7895(7)e$, $B_b = 88.8(1.0)$~GPa, $\Gamma = 1.018(13)$, and $V_0 = 65.314(2)$~\AA$^3$. (c) Mean-squared transverse displacement of F, $U_{11}$~\cite{Wei_etal_Dove_PRL2020}, and the CFN result, $U_{11}^{(0)} + A r_0^2 \Delta(T,P)$, with the same parameters (lines). The common offset $U_{11}^{(0)} = 4.3(1.3)\cdot10^{-4}$~\AA$^2$ and scale factor $A = 0.835(16)$ correct for beam absorption~\cite{Zaliznyak_PRLComment2021,SM_CFN_softening}.}
\label{Fig:PVT}
\vspace{-2mm}
\end{figure}

\begin{figure*}[t!]
\includegraphics[width=\textwidth]{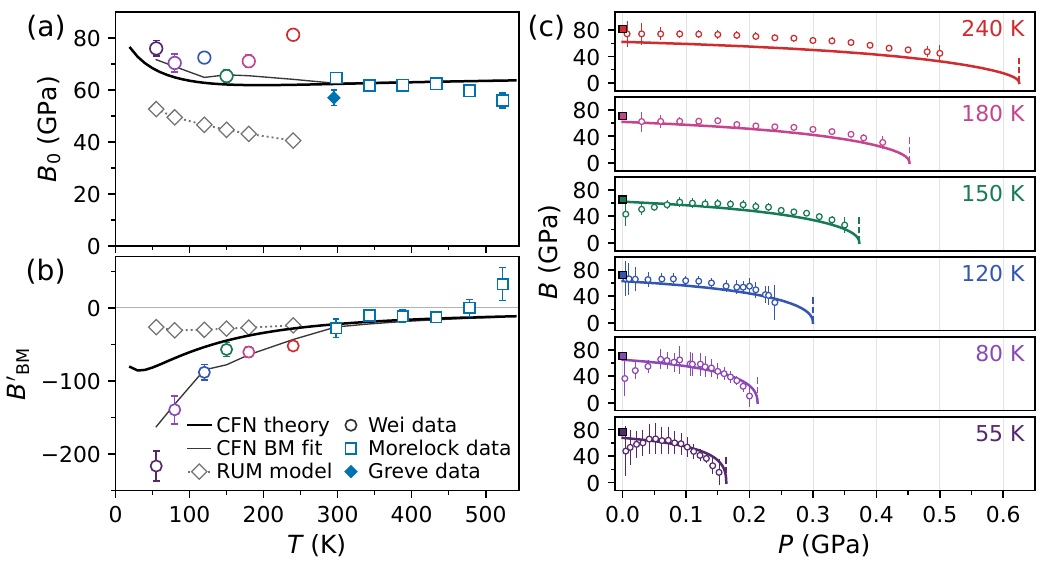}
\caption{Bulk modulus of cubic ScF$_3$. (a) $B_0$ and (b) $B'_{\mathrm{BM}}$ from Birch--Murnaghan fits to the full isotherms of Wei \emph{et~al.}~\cite{Wei_etal_Dove_PRL2020} (circles) and Morelock \emph{et~al.}~\cite{Morelock_JAP2013} (squares), with error bars showing $1\sigma$ fit uncertainties. The filled diamond shows the ambient-pressure value of Ref.~\cite{Greve_JACS2010}. Thick solid lines show $B$ and $\partial B/\partial P$ from CFN theory at $P = 0$, thin solid lines show Birch--Murnaghan fits to CFN isotherms sampled at the measured pressures, and dotted lines with open diamonds show RUM simulations~\cite{SM_CFN_softening}. (c) Bulk modulus along the isotherms. Circles show $B$ obtained by seven-point quadratic Savitzky--Golay differentiation of the Wei isotherms. Error bars show one standard deviation in $B$ propagated using the original Wei marker radii as independent $1\sigma$ uncertainties in $P$ and $V$. Squares at $P = 0$ show $B_0$ and its fit uncertainty from (a)~\cite{SM_CFN_softening}. Solid lines show the CFN prediction $B = -\partial P/\partial\ln V$ from Eq.~\eqref{eq:eos}, evaluated with the global-fit parameters up to the stability limit of the cubic phase, $P_c(T)$, near which $B \propto (P_c-P)^{1/2}$. Vertical dashed lines mark $P_c(T)$.}
\label{Fig:Btheory}
\vspace{-2mm}
\end{figure*}

Where the soft modes are thermally populated, $k_BT \gtrsim \hbar\omega_0\sqrt{\epsilon + \lambda_-}$, the transverse contraction and the elastic strain of the bonds give~\cite{TkachenkoZaliznyak_PRB2021,SM_CFN_softening}
\begin{equation}
\label{eq:eos}
\frac{\Delta V}{V_0}
=\frac{\tilde P-P}{B_b}-\frac{6k_BT\,r_0}{\tilde e^2\lambda_+}
\ln\!\!\left[
\frac{2k_BT(1-e^{-\hbar\omega_+/k_BT})}
{\hbar\omega_0(\sqrt{\epsilon}+\sqrt{\epsilon+2\lambda_-})}
\right] ,
\end{equation}
where the first term comes from bond strain and the second from transverse fluctuations, $\Delta V = V - V_0$, $B_b$ is the bond-stretching modulus, $\omega_+ = \omega_0\sqrt{\epsilon + \lambda_+}$, and the nearly constant zero-point term is absorbed in $V_0$. Here $\tilde P$ enters the gap parameter $\epsilon$ in Eq.~\eqref{eq:eps} and in turn depends on $\epsilon$ through $\omega_+$ in Eq.~\eqref{eq:Ptilde_main}. We solve these equations self-consistently by iteration at each $P$ and $T$ and use the resulting $\epsilon$ and $\tilde P$ in Eq.~\eqref{eq:eos}. The nonlinear temperature dependence of $\tilde P$ at $\epsilon=0$ gives the curvature of the stability line $P_c(T)$, which bends down as $T\to0$ to $P_c(0)\approx 0.07$~GPa [Fig.~\ref{Fig:globalfit}(c) of Ref.~\cite{SM_CFN_softening}]. This curvature is missing in our earlier treatment~\cite{TkachenkoZaliznyak_PRB2021}, which truncated the iterative sequence at the first iteration, treating the phonon pressure as a first-order correction to the strain [Eq.~(C4)]. Neglecting the weak pressure dependence of $\tilde P$ and $\omega_+$ gives the entropic compressibility
\begin{equation}
\label{eq:Bu}
B_u^{-1}=\frac{3k_BT}{8P_0^2r_0^3\lambda_+\sqrt{\epsilon(\epsilon+2\lambda_-)}} .
\end{equation}
At fixed $T$, $\epsilon$ decreases nearly in proportion to $P_c - P$, so that $B_u^{-1} \propto (P_c - P)^{-1/2}$ close to the instability. Transverse fluctuations then dominate the compressibility, and $B$ tends to zero while the Sc--F bonds retain their stiffness. The weak but finite dispersion along M--R, set by $\lambda_-$, keeps the volume finite at $P_c$. The pressure derivative is
\begin{equation}
\label{eq:Bprime}
B'=\left(\frac{B}{B_b}\right)^2B_b'-\frac{\tilde e^2}{3r_0k_BT}\left(\frac{B}{B_u}\right)^2\frac{\lambda_+(\epsilon+\lambda_-)}{\sqrt{\epsilon(\epsilon+2\lambda_-)}} ,
\end{equation}
where $B_b' = \partial B_b/\partial P$. The fluctuation term is negative throughout the cubic phase and diverges as the gap closes, accounting for the large negative $B'$.

Figure~\ref{Fig:PVT} shows the pressure--volume isotherms [panels (a) and (b)] and the mean-squared transverse fluorine displacement $U_{11}$ [panel (c)] from the neutron powder diffraction refinements of Wei \emph{et~al.}~\cite{Wei_etal_Dove_PRL2020}. Panel (b) also includes the synchrotron x-ray powder diffraction isotherms of Morelock \emph{et~al.}~\cite{Morelock_JAP2013}. The RUM simulations in panel (a) show poor agreement with the data and fail to reproduce the pronounced curvature at low temperatures. The volume discrepancy far exceeds the full measured volume change along the corresponding isotherm. In contrast, the CFN equation of state accurately describes both the strongly curved isotherms of Wei \emph{et~al.} at 55--180~K and the nearly linear isotherms of Morelock \emph{et~al.} at 298--523~K [Fig.~\ref{Fig:PVT}(b)]. Agreement is somewhat weaker for the 240~K isotherm, a statistical outlier that may be affected by a systematic measurement error. The lines in panel (b) are from a global fit to the isotherms (excluding this outlier), the ambient-pressure lattice and bond expansion, and the room-temperature bulk modulus~\cite{Greve_JACS2010,SM_CFN_softening}. We fix $\epsilon_0 = 0.006$, $u_0 = 1.00$~\AA, $\lambda_+ = 4.3$, $\lambda_- = 0.005$, and $\hbar\omega_{\mathrm{L}} = 56$~meV at their previously established values~\cite{TkachenkoZaliznyak_PRB2021}. The fit gives $\tilde e=0.7895(7)e$, $B_b=88.8(1.0)$~GPa, $\Gamma=1.018(13)$, and $V_0=65.314(2)$~\AA$^3$. Table~\ref{tab:errors} of the Supplemental Material~\cite{SM_CFN_softening} summarizes the fit results, including the data scale factor, and reports the statistical uncertainties and the sensitivity of the parameters to the fixed inputs. The fitted $\tilde e$ and $\Gamma$ agree with the ambient-pressure fit in Fig.~\ref{Fig:structure_NTE}(e), and $B_b$ agrees with the static DFT bulk modulus of 89~GPa, which provides an independent estimate of the bond modulus~\cite{Oba_PhysRevMat2019,TkachenkoZaliznyak_PRB2021}. Including thermal motion through DFT molecular dynamics gives a zero-pressure bulk modulus of about 59~GPa near 400~K, in agreement with CFN theory and experiment~\cite{Lazar_PRB2015,Morelock_JAP2013}.

With the equation-of-state parameters fixed at their global-fit values, the CFN theory accurately describes the measured pressure and temperature dependence of $U_{11}=\langle u^2\rangle/2$ [Fig.~\ref{Fig:PVT}(c)]. A common offset and scale factor account empirically for beam attenuation~\cite{Zaliznyak_PRLComment2021,SM_CFN_softening}. The increase in $U_{11}$ under compression at low temperatures reflects the growth of the transverse fluctuations responsible for the softening.

Wei \emph{et~al.} quantified the softening by $B_0$ and $B'_{BM}$ of Birch--Murnaghan fits to the whole isotherms. Repeating their analysis reproduces their values and standard errors~\cite{SM_CFN_softening}, and applying it to the CFN isotherms at the measured pressures gives a like-for-like comparison [Fig.~\ref{Fig:Btheory}(a),(b)]. Such analysis averages the slow decrease of $B$ at low pressure and its steep drop near $P_c$. At 55~K this gives $B'_{BM}=-163(16)$~\cite{SM_CFN_softening}, compared with the measured $-216(21)$, while the calculated local derivative at $P=0$ is only $-80$. The irregular temperature dependence of the calculated $B_0$ and $B'_{BM}$ thus reflects how closely each measured isotherm approaches $P_c(T)$. The CFN theory reproduces the pronounced increase in softening observed on cooling. Across the 55--180~K isotherms, $B'_{BM}$ ranges from $-57$ to $-216$ in experiment and from $-64$ to $-163$ in the CFN calculation. The RUM simulations give only $-24$ to $-31$ over 50--240~K. For the five fitted Wei isotherms, the calculated $B'_{BM}$ values agree with experiment within 1.3 times the conservative uncertainty estimates, which account for sensitivity to the data points included and the choice of fitting equation of state~\cite{SM_CFN_softening}. At 55--180~K, the fitted $B_0$ ranges from 65 to 72~GPa in the CFN theory and from 65 to 76~GPa in experiment. At higher temperatures, $B_0$ remains near 60~GPa and the Morelock isotherms are nearly linear~\cite{SM_CFN_softening}.

Figure~\ref{Fig:Btheory}(c) shows that the CFN theory describes the measured pressure dependence of the bulk modulus along the isotherms, including the pronounced softening at low temperatures. Circles are experimental points obtained by seven-point quadratic Savitzky--Golay differentiation of the Wei isotherms, with $1\sigma$ uncertainties propagated from the original marker radii~\cite{SM_CFN_softening}. Squares give the Birch--Murnaghan $B_0$ from panel (a), and solid lines are the CFN predictions. The calculated $B$ decreases slowly at low pressure and then exhibits mean-field-like critical softening, $B\propto(P_c-P)^{1/2}$, as the transverse phonon gap closes on approach to the cubic stability limit $P_c$ (vertical dashed lines). Equation~\eqref{eq:eos} captures this critical behavior by retaining the weak dispersion along M--R. With an averaged lower cutoff, the earlier theory~\cite{TkachenkoZaliznyak_PRB2021} missed this downturn [Fig.~\ref{Fig:globalfit}(a) of Ref.~\cite{SM_CFN_softening}].
$P_c$ rises from 0.16~GPa at 55~K to 0.63~GPa at 240~K. At the ends of the 55--240~K isotherms, the measurements come within 0.01--0.13~GPa of $P_c$ and transverse fluctuations account for 58--76\% of the calculated compressibility. At 298--523~K, the measured pressures remain well below $P_c$ and the transverse contribution is only 30--37\%, corresponding to the nearly linear isotherms in Fig.~\ref{Fig:PVT}(b)~\cite{SM_CFN_softening}.

In conclusion, the CFN theory connects the equation of state and thermomechanical response of underconstrained crystals to floppy phonon modes in a network of stiff bonds under Coulomb tension. We extend the theory of Ref.~\cite{TkachenkoZaliznyak_PRB2021} to the nonlinear elastic response near a pressure-induced structural instability. The agreement with the measured isotherms and fluorine displacements in ScF$_3$ shows how the same microscopic mechanism quantitatively accounts for negative thermal expansion and colossal pressure-induced softening. We thus present a rare example of a quantitative microscopic theory of the equation of state of a crystalline solid. The CFN framework can be extended to nonempty perovskites as well as to a broad class of underconstrained open-framework structures to describe how fluctuations govern their thermal expansion, elasticity and structural stability.

\paragraph{Acknowledgments}Work at Brookhaven National Laboratory was supported by Office of Basic Energy Sciences (BES), Division of Materials Sciences and Engineering, U.S. Department of Energy (DOE), under contract DE-SC0012704. Work at BNL's Center for Functional Nanomaterials (CFN) was sponsored by the Scientific User Facilities Division, Office of Basic Energy Sciences, U.S. Department of Energy, under the same contract.

\paragraph{Data availability}The experimental data analyzed in this work were reported in Refs.~\cite{Wei_etal_Dove_PRL2020,Morelock_JAP2013,Greve_JACS2010,Wendt_2019,TkachenkoZaliznyak_PRB2021}; the values used here were read from the vector graphics of the published figures of Refs.~\cite{Wei_etal_Dove_PRL2020,Morelock_JAP2013} and from Fig.~3(b) of Ref.~\cite{TkachenkoZaliznyak_PRB2021}. The parameters and procedures needed to reproduce the calculations are given in the text and in the Supplemental Material~\cite{SM_CFN_softening}.


%

\onecolumngrid
\clearpage

\pdfbookmark[0]{Supplemental Material}{supplemental-material}
\begin{center}
  {\large\bfseries Supplemental Material for\par}
  \smallskip
  {\large\bfseries Colossal pressure-induced softening in ScF\textsubscript{3}
  explained by entropic elasticity of empty perovskites\par}
  \medskip
  I.~A.~Zaliznyak\textsuperscript{1} and
  A.~V.~Tkachenko\textsuperscript{2}\par
  \smallskip
  {\small
  \textsuperscript{1}Condensed Matter Physics and Materials Science Division,
  Brookhaven National Laboratory, Upton, NY 11973, USA\par
  \textsuperscript{2}Center for Functional Nanomaterials,
  Brookhaven National Laboratory, Upton, New York 11973, USA\par}
  \medskip
  {\small Numbered citations refer to the bibliography of the accompanying Letter.\par}
\end{center}

\twocolumngrid
\setcounter{equation}{0}
\setcounter{table}{0}
\renewcommand{\theequation}{S\arabic{equation}}
\renewcommand{\thetable}{S\arabic{table}}
\setcounter{figure}{0}
\renewcommand{\thefigure}{S\arabic{figure}}
\def\theHequation{S\arabic{equation}}
\def\theHtable{S\arabic{table}}
\def\theHfigure{S\arabic{figure}}
\setcounter{secnumdepth}{2}
\renewcommand{\thesubsection}{S\arabic{subsection}}

\subsection{Coulomb Floppy Network Hamiltonian}
\label{Sec:CFN_Hamiltonian}
The Coulomb Floppy Network (CFN) in ScF$_3$ is formed by stiff Sc--F bonds which we assume to be flexibly jointed at the ionic positions. Its dynamics consists of transverse floppy vibrational modes of fluorine ions, which are central to our description, and longitudinal vibrations of Sc and F ions along the Sc--F bond direction that can be viewed as those of three two-atom linear chains oriented along the $x$, $y$, and $z$ crystallographic directions.

We start by constructing the Hamiltonian that includes the potential energy of nearest-neighbor Sc--F bonds, and the electrostatic interactions between all ions, except for these nearest neighbors whose electrostatic interaction is already incorporated into the bond potential $V_b(r_b)$, where $r_b$ is the system-averaged Sc--F bond length~\cite{TkachenkoZaliznyak_PRB2021},
\begin{equation}
\label{V_b}
V_b(r_b) = V_b^{(0)} + f_0 (r_b-r_0) + \frac{1}{2}\kappa_b (r_b-r_0)^2 +...
\end{equation}
Here the Sc--F bond potential is expanded to quadratic order about the equilibrium bond length $r_b = r = r_0$ in the absence of atomic displacements. In the simplest version of the CFN theory the bond is assumed to be infinitely rigid, with $r_b = r_0 \geq r$. This coarse approximation, which neglects bond expansion, was shown to already provide a reasonable account of negative thermal expansion~\cite{Wendt_2019}. As we show here and in Ref.~\onlinecite{TkachenkoZaliznyak_PRB2021}, accounting for bond expansion via the potential~\eqref{V_b} makes the theory quantitatively accurate.

Since the strong nearest-neighbor attraction is already incorporated into the bond potential $V_b(r_b)$, the remaining Coulomb interaction is repulsive. As a result, Sc--F bonds are under tension, and the parameter $f_0$ represents the bond tension that compensates the net electrostatic (negative) pressure of the CFN, while $\kappa_b$ is the bond stiffness, which can be obtained from \emph{ab initio} calculations, measured optical-phonon frequencies, or the bulk modulus~\cite{Wendt_2019,TkachenkoZaliznyak_PRB2021}.

\AT{ Let  ${\bm u}^{Sc}_{n}$ and   ${\bm u}^F_{n\nu}$ be the displacements of the Sc ion and the three  F ions positioned along the direction $\hat \nu = \hat x,\hat y,\hat z$ in the $n$-th unit cell, respectively. \corr{${\bm p}^{Sc}_{n}$ and} ${\bm p}_{n\nu}^{F}$ are the corresponding momenta.  The overall Hamiltonian of our system has the following form:
\begin{equation}
\label{H_tot}
\begin{split}
\hat H &= 3N\!\left[\frac{(6-M)\tilde e^{\,2}}{r} + 2V_b(r_b)\right] + \\
& +\frac{\kappa_b(r_b)}{2} \sum_{n,\nu}\! \left( \left({u}^{Sc}_{n\nu}- { v}_{n\nu}\right)^2+\left({u}^{Sc}_{n\nu}- {\ v}_{(n-\hat \nu) \nu}\right)^2\right)+\\
& + \sum_{n,\alpha,\nu} \left(\frac{{\bm p}^{\alpha\ 2}_{n\nu}}{2m_\alpha}+ \frac{\tilde e^{\,2}}{2r^{3}}\negthickspace \sum_{n',\alpha',\nu'}\negthickspace {\bm u}^{\alpha}_{n\nu}\!\cdot\!\widehat{\bm G}^{\alpha\alpha'}_{nn',\nu\nu'}\!\cdot\! {\bm u}^{\corr{\alpha'}}_{n'\nu'} \right) .
\end{split}
\end{equation}
Here $N$ is the number of unit cells, $v_{n\nu}=\corr{\hat\nu}\cdot {\bm u}^F_{n\nu}$ are \corr{longitudinal} displacements of F ions,  $r = a/2$ is half the lattice constant;  $M \simeq 2.98$ is the Madelung constant for ScF$_3$, and the effective ionic charges are $3\tilde e$ and $-\tilde e$ for Sc and F ions, respectively. In an ideal ionic crystal $\tilde e = e$, where $e$ is the electron charge, whereas in real materials this value is reduced by covalency ($\tilde e \simeq 0.8e$ in ScF$_3$~\cite{Wendt_2019,Bocharov_LTP2016}). Note that in Eq.~\eqref{V_b} the potential $V_b(r_b)$ is defined for a single Sc--F bond; consequently, the corresponding potential per F ion with two symmetric bonds appearing in Eq.~\eqref{H_tot} is $2V_b(r_b)$. The tensor $\widehat{\bm G}^{\alpha \alpha'}_{nn',\nu\nu'}$ is the dipole-interaction tensor obtained from the second-order expansion of the electrostatic energy in the displacements ${\bm u}^{Sc}_{n}$  and ${\bm u}^{F}_{n\nu}$, corrected for ionic and bond polarizations~\cite{TkachenkoZaliznyak_PRB2021}. The non-zero diagonal terms $\widehat{\bm G}^{FF}_{nn,\nu\nu}$ represent the coupling of the displacement (or polarization) of  F ions to the local quadrupole field.}

\AT{We parameterize  displacements of F ions in terms of their longitudinal and  transverse components:
\begin{align}
& v_{n\nu}=\corr{\hat\nu}\cdot {\bm u}^F_{n\nu}\\
& {\bm u}_{n\nu} ={\bm u}^F_{n\nu}-\hat \nu {v}_{n\nu}, ~~~~~~ \hat \nu \cdot {\bm u}_{n\nu}=0
\end{align}
A key observation is that the bond rigidity only couples to the longitudinal components.  That is why we refer to transverse components ${\bm u}_{n\nu}$ \corr{as} floppy modes. Formally, they only enter the Hamiltonian through the subdominant dipole-dipole term. However, this is only part of the story, as the Hamiltonian must be supplemented by geometric constraints that relate the displacements to the lattice and bond geometry. These constraints lead to the coupling between the floppy transverse modes and the bond tension, as well as introduce strong
anharmonic character into the theory. }

\AT{The first geometric  constraint relates the average bond length $r_b$ and the half-lattice spacing $
r$ to the displacement fields:
\begin{align}\label{r_rb_u_site}
  r_b^2&=\left \langle \sqrt{\left(\hat \nu r +\Delta \bm u  \right)^2}\right\rangle^2_{\rm bonds}\approx\\
  &\approx \left \langle \left(\hat \nu r+\Delta \bm u  \right)^2\right\rangle_{\rm bonds}-\left\langle (\hat \nu \cdot \Delta \bm u  )^2\right\rangle _{\rm bonds} \nonumber
\end{align}
Here $\langle...\rangle_{\rm bonds}$ denotes the average over all Sc-F bonds, and $\Delta \bm u =\bm u^F_{n\nu}-\bm u^{Sc}_{n}$ (or $\Delta \bm u =\bm u^{Sc}_{n}-\bm u^F_{(n-\hat \nu)\nu}$) are relative displacements of the Sc and F ions forming each bond. This constraint can be rewritten as
\begin{align}
r_b^{\corr{2}}=r^2\mathbin{\corr{+}}\left\langle {\bm u}_{n\nu}^2-\corr{{\bm u}^{Sc}_{n}} \cdot({\bm u}_{n\nu}+{\bm u}_{(n-\hat \nu)\nu})+\frac{2}{3}{\bm u}^{Sc\ 2}_{n}\right\rangle _{n,\nu}.
\end{align}
Our key approximation is that we neglect the coupling between the floppy transverse modes and the Sc displacements. This leads to a much  simpler form of this constraint:
\begin{align}
\corr{3N}(r^2 - r_b^2)+ \sum_{n,\nu}\left[{\bm u}_{n\nu}^2+\frac{2}{3}{\bm u}^{Sc\ 2}_{n}\right] = 0 .
\label{r_rb_u_avg}
\end{align}
}

The second set of constraints represent a steric effect that accounts for the short-range contact interaction between nearest-neighbor F ions, which is absent in Eq.~\corr{\eqref{H_tot}}. This interaction is modeled by a hard-sphere steric bound on the transverse displacements,
\begin{equation}
\label{steric_constraint}
\big(u_{n\nu}^{\mu}\big)^2 \le u_0^2 ,
\end{equation}
where $\mu = x,y,z \neq \nu$ and $u_0 \simeq 1$~\AA\ is a phenomenological parameter determined experimentally~\cite{TkachenkoZaliznyak_PRB2021,Handunkanda_PRB2016}. This steric constraint underpins the characteristic anharmonic temperature dependence of phonon energies and the stabilization of the cubic phase in ScF$_3$~\cite{TkachenkoZaliznyak_PRB2021}.

\subsection{Free Energy and Effective Hamiltonian }
\label{Sec:Effective_Hamiltonian}
The geometric constraints in Eqs.~\eqref{r_rb_u_avg} and~\eqref{steric_constraint} add strong anharmonicity to the harmonic Hamiltonian~\corr{\eqref{H_tot}}. The partition function that incorporates these constraints for a system at constant pressure $P$ reads
\begin{equation}
\label{Z_with_constraints}
\begin{split}
Z &= {\bf Tr}\!\left[ e^{-\left(\hat H+PV\right)/k_BT}\right. \\
&\times\left.
\negmedspace \delta\!\left(\sum_{n,\nu} \left(r^{2}-r_b^{2}+{\bm u}_{n\nu}^{2}\corr{{}+\tfrac{2}{3}{\bm u}^{Sc\,2}_{n}}\right) \negmedspace\right)\right. \\
&\times\left.
\prod_{n\nu\mu}
\Theta\!\left(u_{0}^{2}-(u_{n\nu}^{\mu})^{2}\right)
\right] .
\end{split}
\end{equation}
Here $V = N(2r)^3$ is the system volume, which for cubic ScF$_{3}$ is directly determined by \corr{the half lattice constant} $r$. We also note that imposing constant pressure amounts to introducing an additional constraint on the system.

Exponentiating the $\delta$- and $\Theta$-functions~\cite{Reif_book2009,TkachenkoZaliznyak_PRB2021} yields
\begin{equation}
\label{Z_exponentiated}
\begin{split}
Z &= {\bf Tr}\!\left[
e^{-(\hat H+PV)/k_BT}
\prod_{n\nu}\!
\int_{-i\infty}^{i\infty}\negthickspace
e^{-\tilde\kappa(r^{2}-r_b^{2}+{\bm u}_{n\nu}^{2}\corr{+\frac{2}{3}{\bm u}^{Sc\,2}_{n}})}\!
\frac{d\tilde\kappa}{2\pi}
\right.\\[-2pt]
&\!\times\left.
\int_{-i\infty}^{i\infty}\negthickspace
e^{\corr{\tilde\kappa_{n\nu}}\,(u_0^{2}-{\bm u}_{n\nu}^{2})}
\frac{d\tilde\kappa_{n\nu}}{2\pi\,\tilde\kappa_{n\nu}}
\right] ,
\end{split}
\end{equation}
where $\tilde\kappa$ and $\tilde\kappa_{n\nu}$ are Lagrange multipliers enforcing the constraints~\eqref{r_rb_u_avg} and~\eqref{steric_constraint}, respectively.

These Lagrange multipliers, together with the equilibrium values of $r(P,T)$ and $r_b(P,T)$ that determine the equation of state, are obtained by minimizing the free energy $F = -k_BT\ln Z = F(r,r_b,\kappa,\kappa_{n\nu})$,
\begin{equation}
\label{Free_energy}
\begin{split}
F(r,r_b,\kappa,\kappa_{n\nu}) = &
\sum_{n,\nu}\!\left[ \frac{(6-M)\tilde e^{\,2}}{r} + 2V_b(r_b) + \frac{8r^{3}P}{3} \right. \\[-2pt]
&\left.+ \frac{\kappa\,(r^{2}-r_b^{2})}{2}+2k_BT\ln\kappa_{n\nu} - \kappa_{n\nu}u_0^{2} \right] \\[-2pt]
&+ F_{\rm ph} (r,r_b,\kappa,\kappa_{n\nu}).
\end{split}
\end{equation}
Here $\kappa = 2k_BT\,\tilde\kappa$ and $\kappa_{n\nu} = 2k_BT\,\tilde\kappa_{n\nu}$ are Lagrange multipliers rescaled for notational convenience, and $F_{\rm ph}$ is the phonon contribution to the free energy,
\begin{equation}
\label{eq:F_ph}
\begin{split}
\negthickspace F_{\rm ph} (r,r_b,\kappa,\kappa_{n\nu}) &=\! -k_BT\ln\!\left(\! {\bf Tr} \,e^{-(\hat H_{u}+\hat H_{\parallel})/k_BT}\right)\\[-2pt]
&= F_{u}(r,\kappa,\kappa_{n\nu}) + F_{\parallel}(r,r_b,\kappa),
\end{split}
\end{equation}
which contains contributions from both transverse and longitudinal vibrational modes;   $\hat H_{u}$ and $\hat H_{\parallel}$  are the effective unconstrained Hamiltonians for these phonons, respectively:
\begin{equation}
\label{eq:H_u}
\begin{split}
&\hat H_{u} =
\sum_{n,\nu}\!\left[
\frac{{\bm p}_{n\nu}^{2}}{2m_F}
+\frac{\kappa+\kappa_{n\nu}}{2}\,{\bm u}_{n\nu}^{2}
\right.\\[-1pt]
&\left.
+\frac{\tilde e^{\,2}}{2r^{3}}
\negthinspace\sum_{n',\nu' }\negthinspace
{\bm u}_{n\nu}\!\cdot\!\widehat{\bm G}_{nn',\nu\nu'}\!\cdot\!{\bm u}_{n'\nu'}
\right];
\end{split}
\end{equation}
\AT{
\begin{equation}
\label{H_par}
\begin{split}
&\hat H_{\parallel} \approx \sum _n\left(\frac{{\bm p}^{Sc\ 2}_{n}}{2m_{Sc}} +\frac{{\bm p}^{\  2}_{n}}{2m_F}+\kappa{\bm u}^{Sc\ 2}_n\right)+\\
&+\frac{\kappa_b(r_b)}{2} \sum_{n,\nu}\! \left[ \left({u}^{Sc}_{n\nu}- { v}_{n\nu}\right)^2+\left({u}^{Sc}_{n\nu}- {\ v}_{(n-\hat \nu) \nu}\right)^2\right].
\end{split}
\end{equation}
Here $p_{n}$ and ${\bm p}_{n\nu}$ are longitudinal and transverse components of ${\bm p}^F_{n\nu}$. The constraints~\eqref{r_rb_u_avg} and~\eqref{steric_constraint} are represented by quadratic terms in the displacements weighted by the corresponding Lagrange multipliers, $\kappa$ and $\kappa_{n\nu}$. We have neglected the subdominant dipole-dipole term in the context of $\hat H_\parallel$, which also led to its full decoupling from $\hat H_u$. }

Minimization of the free energy \eqref{Free_energy} with respect to $\kappa$ restores the geometric constraint~\corr{\eqref{r_rb_u_avg}}, while minimization of $F$ with respect to $\kappa_{n\nu}$ yields their equilibrium value,
\begin{equation}
\label{eq:kappa_T}
\kappa_{n\nu} = \kappa_T = \frac{2k_BT}{u_0^2-\corr{\frac{1}{2}}\langle{\bm u}_{n\nu}^2\rangle} \mathrel{\corr{\approx}} \frac{2k_BT}{u_0^2-\corr{\frac{1}{2}(r_b^2-r^2)}} .
\end{equation}
The steric constraint thus adds an additional temperature-dependent spring constant to the transverse phonon Hamiltonian. Neglecting $\langle{\bm u}_{n\nu}^2\rangle \ll u_0^2 \sim r_0^2$ yields, to leading order, $\kappa_T \simeq 2k_BT/u_0^2$~\cite{TkachenkoZaliznyak_PRB2021}.

Minimization of the free energy with respect to $r$ yields the equilibrium value of $\kappa$,
\begin{equation}
\label{eq:kappa}
\kappa = \frac{(6-M)\tilde e^2}{r^3} - 8rP -\frac{1}{3Nr}\left.\frac{\partial F_{\rm ph} }{\partial r}\right|_{\kappa, \kappa_T, r_b},
\end{equation}
where the partial derivative of the phonon free energy~\eqref{eq:F_ph} is taken at fixed $\kappa$, $\kappa_T$, and $r_b$.
Minimization of the free energy with respect to the bond length $r_b$ determines the bond tension,
\begin{equation}
\label{eq:rb}
\kappa r_b = 2f_0 + 2\kappa_b (r_b - r_0) + \frac{1}{3N}\left.\frac{\partial F_{\rm ph} }{\partial r_b}\right|_{\kappa, \kappa_T, r} ,
\end{equation}
where the partial derivative is taken at fixed $\kappa$, $\kappa_T$, and $r$.

The partial derivatives in Eqs.~\eqref{eq:kappa}--\eqref{eq:rb} can be straightforwardly evaluated from the phonon free energy~\eqref{eq:F_ph} upon diagonalization of the (quasi-)harmonic phonon Hamiltonians $\hat H_u$ and $\hat H_{\parallel}$ (see below). The transverse-phonon Hamiltonian $\hat H_u$~\eqref{eq:H_u} does not depend on $r_b$ and contributes only to the derivative in Eq.~\eqref{eq:kappa}, while the spring constant for longitudinal phonons depends on $r_b$ and thus contributes to the derivative in Eq.~\eqref{eq:rb}. On the other hand, these derivatives can be identified as partial contributions to the phonon pressure,
\begin{equation}
\label{tilde_P}
\tilde P = -\frac{\partial \mathcal{F}_{\rm ph}}{\partial V}
= -\frac{1}{24Nr^2}\frac{\partial \mathcal{F}_{\rm ph}}{\partial r} ,
\end{equation}
where the derivative is evaluated for the phonon free energy at equilibrium, $\mathcal{F}_{\rm ph} = F_{\rm ph}(r,r_b(r),\kappa(r),\kappa_{n\nu}(r))$, with $\kappa$, $\kappa_{n\nu}$, and $r_b$ all at their equilibrium values expressed through $r$. In terms of free energy \eqref{eq:F_ph} we can thus write,
\begin{equation}
\label{eq:P_phonon}
\begin{split}
\tilde P = -\frac{1}{24Nr^2}& \left(\frac{\partial F_{\rm ph}}{\partial r} + \AT{\frac{\partial r_b}{\partial r}} \frac{\partial F_{\rm ph}}{\partial r_b} \right. \\
&\left. + \frac{\partial F_{\rm ph}}{\partial \kappa}\frac{d\kappa}{dr}+\frac{\partial F_{\rm ph}}{\partial \kappa_T}\frac {d\kappa_T}{dr}\right) ,
\end{split}
\end{equation}
so that Eq.~\eqref{eq:kappa} for $\kappa$ becomes
\begin{equation}
\label{eq:kappa_Ptilde}
\begin{split}
\kappa- \frac{r_b^2-r^2}{2r}\frac{d\kappa}{dr} &= \frac{(6-M)\tilde e^2}{r^3} - 8r(P-\tilde{P}) \\
&+ \frac{r_b^2-r^2}{2r}\frac{d\kappa_T}{dr} + \frac{1}{3Nr_b} \frac{\partial F_{\rm ph}}{\partial r_b} .
\end{split}
\end{equation}

Equations~\eqref{eq:F_ph} and \eqref{eq:rb}, together with the constraints \eqref{r_rb_u_site}--\eqref{steric_constraint} and a model Hamiltonian for longitudinal vibrations $\hat H_{\parallel}$, self-consistently determine the equation of state, $r=r(P,T)$. They form a system of nonlinear integro-differential equations that can be solved iteratively by expanding in the small parameter $\langle{\bm u}^2\rangle/\corr{r_0^2} \sim (r-r_0)/r_0 \sim (r_b-r_0)/r_0$, corresponding to linear thermal expansion.

\subsection{Bond strain and bulk moduli}
\label{Sec:Bond_strain}
To linear order, Eq.~\eqref{eq:kappa_Ptilde} reduces to
\begin{equation}
\label{eq:kappa_linear}
\kappa = \frac{(6-M)\tilde e^2}{r_b^3} - 8r_b(P-\tilde{P}) + \frac{1}{3Nr_b} \frac{\partial F_{\rm ph}}{\partial r_b} .
\end{equation}
Combining this with Eq.~\eqref{eq:rb} for the bond tension yields
\begin{equation}
\label{eq:rb_linear}
f_0 + \kappa_b (r_b - r_0) = 4r_b^2\left( \frac{(6-M)\tilde e^2}{8r_b^4} - (P-\tilde{P})\right) ,
\end{equation}
which has a transparent physical meaning: it shows that the bond tension balances the combined electrostatic, phonon, and external pressures. It follows immediately that the bond tension compensating the Coulomb repulsion of the floppy network in the absence of displacements at $P=0$ is
\begin{equation}
\label{eq:f0}
f_0 = \frac{(6-M)\tilde e^2}{2r_0^2} \equiv \frac{1}{2}\kappa_0 r_0 ,
\end{equation}
where $\kappa_0$ is the electrostatic ``spring constant'' of the CFN,
\begin{equation}
\label{eq:kappa0}
\kappa_0 =  \frac{(6-M)\tilde e^2}{r_0^3} .
\end{equation}

Keeping only linear terms in strain in Eq.~\eqref{eq:rb_linear} yields a simple expression for the bond-strain deformation in response to the phonon and external pressures,
\begin{equation*}
\label{eq:rb_fully_linear}
\kappa_b (r_b - r_0) = -\kappa_0 (r_b - r_0) - 4r_0^2(P-\tilde{P}) ,
\end{equation*}
\begin{equation}
\label{eq:Delta_rb}
\frac{r_b-r_0}{r_0} = \frac{\tilde{P}-P}{3B_b} ,
\end{equation}
which is our final result. The equation of state, $r=r(P,T)$, is then obtained from Eq.~\eqref{eq:Delta_rb} by adding the contribution
\begin{equation}
\label{eq:rb-r}
\frac{r-r_b}{r_0} = -\frac{\langle{\bm u}_{n\nu}^2\rangle}{2\corr{r_0^2}} ,
\end{equation}
calculated with the effective Hamiltonian $\hat H_u$ of Eq.~\eqref{eq:H_u} using the parameters $\kappa$ and $\kappa_T$ evaluated to zeroth order in strain~\cite{TkachenkoZaliznyak_PRB2021}. Here
\begin{equation}
\label{eq:B_b_kappa}
B_b = \frac{\kappa_b+\kappa_0}{12r_b}
= \left[-\frac{3}{r_0}\frac{\partial r_b}{\partial P}\right]^{-1}
\end{equation}
has the meaning of a ``bare'' bulk modulus associated with the bond rigidity, which can be obtained from \emph{ab initio} DFT calculations, while the full bulk modulus of the crystal is given by
\begin{equation}
\label{eq:B_full}
B^{-1} = -\frac{\partial \ln V}{\partial P}
= -\frac{3}{r}\frac{\partial r}{\partial P} .
\end{equation}
By virtue of the constraint~\eqref{r_rb_u_site}, the full bulk modulus is a combination of the bond modulus $B_b$ and the entropic modulus $B_u$~\cite{TkachenkoZaliznyak_PRB2021},
\begin{equation}
\label{eq:Bu_def}
B_u^{-1} =  -\frac{3}{r_0}\frac{\partial (r-r_b)}{\partial P} ,
\end{equation}
\begin{equation}
\label{eq:B_SM}
B^{-1} = B_b^{-1} + B_u^{-1} .
\end{equation}
This shows that entropic compressibility makes the bulk modulus of a CFN crystal lower than its ``bare'' bulk modulus $B_b$.

\subsection{Phonon Pressure}
\label{Sec:Phonon_Pressure}
The partial derivatives in Eqs.~\eqref{eq:kappa}--\eqref{eq:rb} that contribute to the phonon pressure~\eqref{eq:P_phonon} can be evaluated from the phonon free energy~\eqref{eq:F_ph}, obtained upon diagonalization of the quasi-harmonic phonon Hamiltonians $\hat H_u$ and $\hat H_{\parallel}$ in wave vector space,
\begin{equation}
\label{eq:F_phonon}
F_{\rm ph} (r,r_b,\kappa,\kappa_{n\nu}) \!=\!
\sum_{{\bm q}, \sigma}\negthickspace\left[ k_BT\ln\!\left(\! 1- \,e^{-\frac{\hbar \omega_{\bm q}^{(\sigma)}}{k_BT}} \right)
\negthickspace+ \frac{1}{2}{\hbar \omega_{\bm q}^{(\sigma)}}\right] \!.
\end{equation}
Here the summation runs over the wave vectors ${\bm q}$ in the \corr{Brillouin zone} and all phonon modes $\hbar \omega_{\bm q}^{(\sigma)}$ indexed by $\sigma$, including six transverse floppy phonons $\{u\}$ and six longitudinal Sc--F phonons, corresponding to three hard bond-stretching optical modes and three acoustic modes. The corresponding contributions to the phonon pressure~\eqref{eq:P_phonon} are given by
\begin{equation}
\label{eq:dFphdr}
\frac{\partial F_{\rm ph}}{\partial r} = \sum_{{\bm q}, \sigma} \!\left(n(\hbar\omega_{\bm q}^{(\sigma)})+\frac{1}{2}\right)
\frac{\partial \hbar\omega_{\bm q}^{(\sigma)}}{\partial r} ,
\end{equation}
where $n(\hbar\omega_{\bm q}^{(\sigma)})$ is the Bose occupation factor; similar expressions hold for the derivatives with respect to $r_b$, $\kappa$, and $\kappa_T$.

The transverse floppy phonon dispersion is given by
\begin{equation}
\label{eq:omega_u}
\omega_{\bm q}^{(\sigma)}=\sqrt{\frac{\kappa+\kappa_T}{m_F}+\frac{\tilde{e}^2}{m_Fr^3}\gamma_{\bm q}^{(\sigma)}},
\end{equation}
where $\gamma_{\bm q}^{(\sigma)}$ ($\sigma=1,\ldots,6$) are the eigenvalues of the Fourier-transformed dipole-interaction matrix $\widehat{\bm G}_{nn',\nu\nu'}$~\cite{TkachenkoZaliznyak_PRB2021}. This yields the following contribution to Eq.~\eqref{eq:kappa} and to the phonon pressure~\eqref{eq:P_phonon},
\begin{equation}
\label{eq:dFudr}
\begin{split}
-\frac{1}{3N}\frac{\partial F_{\rm u}}{\partial r}
&= \frac{1}{2rN}\negthickspace
\sum_{{\bm q},\,\sigma\in\{u\}}\!
\hbar\omega_{\bm q}^{(\sigma)}
\left(n(\hbar\omega_{\bm q}^{(\sigma)})+\frac{1}{2}\right) \\
&\quad
- \frac{3(\kappa+\kappa_T)}{2r m_F}
\frac{1}{3N}\negthickspace
\sum_{{\bm q},\,\sigma\in\{u\}}\!
\frac{\corr{\hbar}\left[n(\hbar\omega_{\bm q}^{(\sigma)})+\frac{1}{2}\right]}
{\corr{\omega_{\bm q}^{(\sigma)}}} \\
&= \frac{1}{2r}\langle E_u \rangle
- 3(\kappa+\kappa_T)\frac{\langle{\bm u}_{n\nu}^2\rangle}{2r} .
\end{split}
\end{equation}
Here $\langle E_u \rangle = 2K_u$ is the total energy of transverse phonon modes per unit cell, and $K_u$ is the kinetic energy of transverse vibrations.

Substituting this result into Eq.~\eqref{eq:kappa} yields
\begin{equation}
\label{eq:kappa_Pu}
\kappa = \frac{(6-M)\tilde e^2}{r^3} - 8r(P-\tilde{P}_u-\tilde{P}_\parallel) - 3\kappa\frac{\langle{\bm u}_{n\nu}^2\rangle}{2\corr{r^2}} ,
\end{equation}
where $\tilde P_u$ denotes the partial pressure associated with the transverse floppy phonons, given by the density of kinetic energy of transverse vibrations with a small correction proportional to $\kappa_T\langle{\bm u}_{n\nu}^2\rangle$,
\begin{equation}
\label{eq:Pu}
\tilde{P}_u = \frac{1}{(2r)^3}\left( \frac{1}{2}\langle E_u \rangle - 3\kappa_T\frac{\langle{\bm u}_{n\nu}^2\rangle}{2} \right) .
\end{equation}
The van der Waals--type correction accounts for the hard-sphere interaction energy; it is subleading and can be neglected. The term $\tilde P_\parallel$ denotes the contribution of longitudinal phonons appearing in Eq.~\eqref{eq:dFphdr}.

Linearizing Eq.~\eqref{eq:kappa} in strain directly yields
\begin{equation}
\label{eq:rb-r0_Pu}
\begin{split}
\frac{r_b-r_0}{r_0} &= -\frac{4r_0}{\kappa_0+\kappa_b}\left(P\mathbin{\corr{+}}\frac{1}{24Nr_0^2}\left.\frac{\partial F_{\rm ph} }{\partial r}\right|_{\kappa, \kappa_T, r_b}\right) \\
&+ \frac{3\kappa_0}{2(\kappa_0+\kappa_b)} \frac{r_b-r}{r_0} .
\end{split}
\end{equation}
Combining this with Eq.~\eqref{eq:dFudr} we recover the result \eqref{eq:Delta_rb},
\begin{equation}
\label{eq:Delta_rb_Pu}
\frac{r_b-r_0}{r_0} = \frac{4r_0}{\kappa_0+\kappa_b} (\tilde{P}_u+\tilde{P}_\parallel-P) .
\end{equation}
The last term $\sim \kappa\langle{\bm u}_{n\nu}^2\rangle$ in Eq.~\eqref{eq:rb-r0_Pu} cancels the same term in the derivative \eqref{eq:dFudr}, while the remaining term $\sim \kappa_T\langle{\bm u}_{n\nu}^2\rangle$ in the derivative is included in the floppy-phonon pressure as Van der Waals--type correction.

\AT{Equation~(\ref{H_par}) shows that the longitudinal part of the Hamiltonian decomposes into three independent one-dimensional Sc--F chains (one for each cubic direction). For a given chain, it is convenient to characterize the local restoring forces by the \emph{Einstein frequencies} of the two sublattices. For the Sc ion, the longitudinal displacement is confined by both the two Sc--F bonds of stiffness $\kappa_b$ and the on-site harmonic term $\kappa\,u_{\rm Sc}^2$, yielding
\begin{equation}
\omega_{\rm Sc}^{2} \;=\; \frac{2(\kappa_b+\kappa)}{m_{\rm Sc}}.
\end{equation}
For the F ion (which is not pinned on-site in Eq.~\corr{\eqref{H_par}}), the corresponding Einstein frequency is set solely by the two adjacent Sc--F bonds,
\begin{equation}
\omega_{\rm F}^{2} \;=\; \frac{2\kappa_b}{m_{\rm F}}.
\end{equation}
The Bloch modes of the chain are hybridized Sc--F vibrations, and the $q$-dependence enters through the phase factor across the Sc--F separation $a/2$, i.e.\ via $\cos(qa/2)$. As a result, the two longitudinal branches (acoustic-like and optical-like) can be written in closed form as
\begin{equation}
\omega_{\pm}^2(q)
=
\frac{\omega_{Sc}^{2}+\omega_{F}^{2}}{2}
\;\pm\;
\sqrt{
\frac{\big(\omega_{Sc}^{2}-\omega_{F}^{2}\big)^2}{4}
+
\frac{4\kappa_b^{2}\cos^{2}\!\left(\hat \nu \cdot{\bm q}r\right)}{m_{\rm Sc}m_{\rm F}}
}\,
\end{equation}
Here the square-root term makes explicit that the dispersive hybridization strength is controlled by $\kappa_b$ and is maximal at the zone center, while it vanishes at the zone boundary where the Sc and F motions decouple.
}

\AT{The pressure of longitudinal phonons can be written as
\begin{align}
  \corr{\tilde P_\parallel} =\corr{-}\frac{1}{24Nr^2} &\left(\frac{d r_b}{d r} \frac{\partial F_{\parallel}}{\partial r_b}+\frac{d\kappa}{dr}\frac{\partial F_{\parallel}}{\partial \kappa}+\frac{\partial F_{\parallel}}{\partial r}\right)\approx\\
  &\approx \corr{-}\frac{1}{24Nr^2} \frac{\partial F_{\parallel}}{\partial r_b}\approx\corr{-}\frac{r_b}{6
  \kappa_b}\frac{\partial \kappa_b}{\partial r_b} \frac{\langle E_\parallel\rangle}{V}
\end{align}
This implies that the  effective Grüneisen parameter, a coefficient between energy density and phonon pressure, is dominated by the \corr{anharmonicity} of the bond potential $V_b$:
\begin{equation}
    \Gamma\approx \corr{-}\frac{r_b}{6
  \kappa_b}\frac{\partial \kappa_b}{\partial r_b}.
\end{equation}
}
\AT{
For the sake of simplicity, we account for all the longitudinal phonons  within an Einstein approximation, by neglecting dispersion and assigning them a single frequency $\hbar\omega_{\mathrm{L}}=\hbar(\omega_{Sc}+\omega_F)/2$:
\begin{equation}
\tilde P_{\parallel}\approx\frac{\corr{6}\Gamma k_BT} {v_0} \Phi\left(\frac{\hbar\omega_{\mathrm{L}}}{k_BT}\right) ,
\end{equation}
Here,   $\Phi(x)=x/(\exp(x)-1)$ is the Bose-Einstein correction
function to the equipartition theorem (Bernoulli function), and $\hbar\omega_{\mathrm{L}} \approx 56$~meV was determined as an average of the Einstein modes for  Sc and longitudinal F oscillations~\cite{TkachenkoZaliznyak_PRB2021}\corr{; $v_0 = (2r_0)^3$ is the unit cell volume, which contains six longitudinal modes}. }

\AT{ The fact that $\tilde P_\parallel $ is dominated by bond anharmonicity, leads to a nearly complete cancellation in  Eq. (\ref{eq:kappa_linear}) for $\kappa$:
\begin{equation}
\label{eq:kappa_linear1}
\kappa = \frac{(6-M)\tilde e^2}{r_b^3} - 8r_b(P-\tilde{P}_u) .
\end{equation}}
\corr{Equation~\eqref{eq:kappa_linear1} implies that only the pressure of the transverse phonons, $\tilde P_u$, enters the gap parameter, whereas Eq.~\eqref{eq:kappa_Pu} and the expression for $\epsilon(T,P)$ used in the main text, Eq.~\eqref{eq:epsilon}, contain the total phonon pressure, $\tilde P = \tilde P_u + \tilde P_\parallel$. The fit of thermal expansion in Fig.~\ref{Fig:structure_NTE}(e) and the equation of state in Fig.~\ref{Fig:PVT} of the main text use the latter; the result obtained with $\tilde P_u$ only is given below, in the description of the global fit.}

\subsection{Soft-Mode Dispersion and Density of States}
\label{Sec:Soft_modes}
Diagonalization of the dipole tensor $\widehat{\bm G}$ gives the transverse phonon spectrum:
\begin{equation}
\label{eq:phonon}
\hbar\omega_{\bm q}^{(\sigma)}=\hbar\omega_0\sqrt{\corr{\epsilon+\gamma_{\bm q}^{(\sigma)}-\gamma_{\min}}}\geq \hbar\omega_0 \sqrt{\epsilon}
\end{equation}
where $\omega_0=\tilde e/(r^{3/2}\sqrt{m_F})$\corr{, $\gamma_{\min}$ is the minimum of $\gamma_{\bm q}^{(\sigma)}$,} and $P_0=\tilde e^2/(8r_0^4)$. $\epsilon$ is the key parameter that determines the behavior of the system since it sets the scale of the gap in the transverse phonon spectrum. Closing of this gap signifies instability of the cubic phase. \corr{According to Eqs.~\eqref{eq:omega_u} and \eqref{eq:kappa_Pu}, this} control parameter is highly sensitive to applied pressure that has a destabilizing effect.  Due to the presence of steric constraints, temperature renormalizes the gap upward, providing stabilization:      \begin{equation}
\label{eq:epsilon}
\epsilon(T,P)=\epsilon_0+\frac{\chi T+\tilde P- P}{P_0},\qquad \chi=\frac{k_B}{4ru_0^2}.
\end{equation}
This linear dependence on $T$ and $P$ corresponds to the entropic stabilization mechanism discussed in Ref.~\cite{TkachenkoZaliznyak_PRB2021}. Here we also included a subdominant effect of phonon pressure, $\tilde P$.

Near the $M$–$R$ line, the soft rotating-breathing modes (RBMs) of the CFN have weak dispersion along the line and strong dispersion transverse to it. Expanding Eq.~(\ref{eq:phonon}) about the minimum on the MR line gives
\begin{equation}
\label{eq:disp}
\omega^2=\omega_0^2\left(\epsilon+\frac{3\lambda_+(a\bm q_\perp)^2}{4\pi}+2\lambda_-\sin^2\frac{q_\parallel a}{2}\right),
\end{equation}
where $q_\parallel$ and $\bm q_\perp$ denote deviations along and perpendicular to the MR line, respectively. The anisotropy $\lambda_-\ll\lambda_+$ captures the flatness of the soft-mode manifold.

The corresponding density of states (DOS) follows as
\begin{equation}
\label{eq:DOS}
g_\omega=\frac{2\omega}{\omega_0^2\lambda_+}\int_0^1\Theta\left(\omega-\omega_x\right)dx,
\end{equation}
Here
\begin{equation}
\omega_x=\omega_0\sqrt{\epsilon+2\lambda_-\sin^2(\pi x)}
\end{equation}
This form smoothly connects to the linear CFN DOS up to the cutoff $\omega_+=\omega_0\sqrt{\epsilon+\lambda_+}$, with normalization $\int g_\omega d\omega=1$.

The phonon pressure combines  the contributions from soft floppy transverse phonons and hard longitudinal modes:
\begin{equation}
\label{P_tilde}
 \tilde P\approx\frac{3k_BT} {v_0}\left[D_2\left(\frac{\hbar\omega_{+}}{k_BT}\right)+2\Gamma \Phi\left(\frac{\hbar\omega_{\mathrm{L}}}{k_BT}\right) \right]
\end{equation}
Here,  $\hbar \omega_{\mathrm{L}} \approx 56$~meV,  $\Phi(x)=x/(\exp(x)-1)$ is the Bose-Einstein correction function to the equipartition theorem (Bernoulli function) and $D_2(x) = 2/x^2 \int_0^x x'^2(\exp(x')-1)^{-1} dx'$ is a 2D Debye function.

\subsection{Negative Thermal Expansion and Equation of State}
\label{Sec:EOS}

In the limit of rigid Sc–F bonds, the lattice contraction due to transverse fluctuations is determined by the CFN geometric constraint:
\begin{equation}
\label{Delta}
\Delta=\frac{r-r_b}{r_0}=-\frac{\braket{\bm u^2}}{2r_0^2}=-\frac{\hbar}{r_0^2m_F}\int_0^\infty\frac{(n_\omega+1/2)g_\omega}{\omega}d\omega,
\end{equation}
where $n_\omega=(e^{\hbar\omega/k_BT}-1)^{-1}$. Evaluating the integral yields
\begin{equation}
\label{eq:Delta1}
\Delta=\frac{r_0}{\tilde e^2\lambda_+}\Big[\hbar(\omega_--\omega_+)+2k_BT\int_0^1\ln\frac{1-e^{-\hbar\omega_x/k_BT}}{1-e^{-\hbar\omega_+/{k_BT}}}dx\Big],
\end{equation}
where $\omega_-=\omega_0\sqrt{\epsilon+\lambda_-}$.

For $k_BT\gtrsim\hbar\omega_-$, expansion of the logarithm gives an analytic form for $\Delta$. Combining it with the effect of bond stretching gives
\begin{equation}
\label{eq:eos_SM}
\frac{r-r_0}{r_0}=-\frac{2k_BT r_0}{\tilde e^2\lambda_+}\ln\!\left[\frac{2k_BT(1-e^{-\hbar\omega_+/{k_BT}})}{\hbar\omega_0(\sqrt{\epsilon}+\sqrt{\epsilon+2\lambda_-})}\right]+\frac{\tilde P-P}{3B_b}.
\end{equation}
Here $B_b$ is the bond-stretching part of the bulk modulus, \corr{Eq.~\eqref{eq:B_b_kappa}. In deriving this result we used $\ln(1-e^{-y}) \approx \ln y - y/2$ for $y = \hbar\omega_x/k_BT$ in Eq.~\eqref{eq:Delta1} and $\int_0^1\ln[\epsilon+2\lambda_-\sin^2(\pi x)]dx = 2\ln[(\sqrt{\epsilon}+\sqrt{\epsilon+2\lambda_-})/2]$. The term linear in $y$ nearly cancels $\hbar\omega_-$ in Eq.~\eqref{eq:Delta1}, and the remaining zero-point contribution, $-r_0\hbar\omega_+/(\tilde e^2\lambda_+)$, which is nearly independent of $\epsilon$, is absorbed in the definition of $r_0$. For the parameters of ScF$_3$ obtained below, this constant amounts to $-0.5\%$ of the volume, and the terms neglected in the expansion vary by less than $2\cdot 10^{-3}$~\AA$^3$ ($3\cdot10^{-5}$ of the unit cell volume) over the pressure and temperature range of the data in Fig.~\ref{Fig:PVT}.}

Note that the  total experimentally measured modulus $B$ combines it with entropic  contributions,
\begin{equation}
B^{-1}=B_u^{-1}+B_b^{-1},
\end{equation}
where
\begin{equation}
B_u^{-1}=\frac{3}{8P_0^2r_0^3\lambda_+}\times\begin{cases}
\frac{k_BT}{\sqrt{\epsilon(\epsilon+2\lambda_-)}}, & T\gtrsim\hbar\omega_-/k_B,\\[4pt]
\frac{\hbar\omega_0}{2\sqrt{\epsilon+\lambda_-}}, & T\ll\hbar\omega_-/k_B.
\end{cases}
\end{equation}

\begin{corrblock}
\subsection{Global fit of the thermal expansion, the bond expansion, and the equation-of-state data \texorpdfstring{$V(P,T)$}{V(P,T)}}
\label{Sec:Fit}

\begin{table*}[!t]
\color{\corrcolor}
\caption{\corr{Global-fit values and uncertainties for the six fitted parameters and the bulk modulus $B$ calculated at $P=0$ and $T=295$~K. The covariance $1\sigma$ errors of the fitted parameters are the square roots of the diagonal entries of $(J^{\mathsf{T}}J)^{-1}\chi^2/(N-n)$, where $J$ is the Jacobian of the weighted residuals, $N=777$ is the number of data points, and $n=6$ is the number of fitted parameters. The covariance error in $B$ is obtained by linear propagation using the full matrix. For each quantity, the uncertainties for the $1\sigma$ and $3\sigma$ confidence intervals (CIs), corresponding to nominal confidence levels of 68.27\% and 99.73\% for a $\chi^2$ distribution with one degree of freedom, are obtained by varying that quantity while reoptimizing the fit at each value until $\chi^2$ rises above its minimum by 1 (by $1/(N-n)$ in reduced $\chi^2$) for the $1\sigma$ CI and by 9 (by $9/(N-n)$ in reduced $\chi^2$) for the $3\sigma$ CI. The CI endpoints are reported as lower and upper uncertainties relative to the global-fit value. For the refits with varied inputs described in the text, RMS gives the root-mean-square shift from the global-fit value and Range gives the minimum and maximum values obtained.}}
\label{tab:errors}
\begin{ruledtabular}
\setlength{\tabcolsep}{2.5pt}
\begin{tabular}{@{}lrrrrrl@{}}
Quantity & Global-fit value & Covariance $1\sigma$ & $1\sigma$ CI (68.27\%) & $3\sigma$ CI (99.73\%) & RMS & Range \\
\hline
$\tilde e/e$ & 0.78953 & 0.00074 & $\pm 0.00077$ & $-0.00230$/$+0.00231$ & 0.014 & $[0.765, 0.826]$ \\
$B_b$ (GPa) & 88.79 & 0.96 & $\pm 1.00$ & $-2.97$/$+3.02$ & 1.1 & $[85.1, 89.5]$ \\
$\Gamma$ & 1.018 & 0.013 & $\pm 0.013$ & $-0.039$/$+0.040$ & 0.05 & $[0.82, 1.04]$ \\
$V_0$ (\AA$^3$) & 65.3144 & 0.0022 & $\pm 0.0023$ & $-0.0068$/$+0.0070$ & 0.007 & $[65.292, 65.321]$ \\
$V$ scale factor & 0.997586 & 0.000033 & $\pm 0.000034$ & $\pm 0.000102$ & 0.000089 & $[0.997359, 0.997759]$ \\
$(r-r_0)/r_0$ offset & $-0.000148$ & 0.000163 & $\pm 0.000171$ & $\pm 0.000512$ & 0.000061 & $[-0.000241, 0.000050]$ \\
$B(0,295\,\mathrm{K})$ (GPa) & 62.32 & 0.52 & $\pm 0.54$ & $\pm 1.61$ & 0.2 & $[61.7, 62.7]$ \\
\end{tabular}
\end{ruledtabular}
\end{table*}

\begin{figure}[!ht]
\centering
\includegraphics[width=\columnwidth,height=0.70\textheight,keepaspectratio]{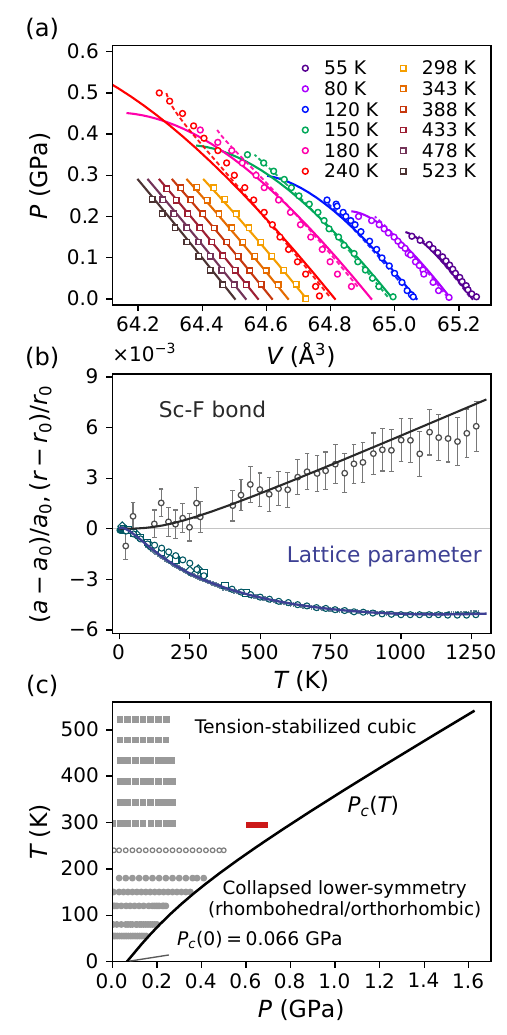}
\caption{\corr{Global CFN fit for cubic ScF$_3$ (solid lines, Table~\ref{tab:errors}). (a) Isotherms of Wei \emph{et~al.}~\cite{Wei_etal_Dove_PRL2020} (circles) and Morelock \emph{et~al.}~\cite{Morelock_JAP2013} (squares, volumes divided by the refined scale factor, 0.9976) and the CFN isotherms, drawn up to the limit of stability (lines); the 240~K isotherm was excluded from the global fit. Short-dashed lines show the earlier approximation~\cite{TkachenkoZaliznyak_PRB2021} over the measured pressure ranges. (b) Relative changes at ambient pressure in the Sc--F bond length (circles; Fig.~3(b) of Ref.~\onlinecite{TkachenkoZaliznyak_PRB2021}), with the CFN result $\tilde P/(3B_b)$, and in the lattice parameter~\cite{Greve_JACS2010,Wendt_2019}, with the corresponding CFN result (line). Lattice symbols follow Fig.~\ref{Fig:structure_NTE}(e). (c) Stability limit of the cubic phase, $P_c(T)$ [Eq.~\eqref{eq:Pc}], and measured $(P,T)$ points with the symbol shapes of (a) and open circles at 240~K. The red bar marks the reported ambient-temperature transition range of 0.6--0.7~GPa~\cite{Wei_etal_Dove_PRL2020,Greve_JACS2010}.}}
\label{Fig:globalfit}
\end{figure}

In terms of volume, Eq.~\eqref{eq:eos_SM} gives the equation of state used in the main text,
\begin{equation}
\label{eq:eos_V}
\begin{split}
\frac{V - V_0}{V_0} &= \frac{\tilde P - P}{B_b} \\
&- \frac{6k_BT r_0}{\tilde e^2\lambda_+}\ln\!\left[\frac{2k_BT(1-e^{-\hbar\omega_+/{k_BT}})}{\hbar\omega_0(\sqrt{\epsilon}+\sqrt{\epsilon+2\lambda_-})}\right] ,
\end{split}
\end{equation}
where $V_0 = (2r_0)^3$, $\omega_0$ and $P_0$ are evaluated at $r = r_0$, $\epsilon(T,P)$ is given by Eq.~\eqref{eq:epsilon}, and $\tilde P(T,P)$ by Eq.~\eqref{P_tilde}. Because $\tilde P$ depends on $\epsilon$ through $\omega_+ = \omega_0\sqrt{\epsilon+\lambda_+}$, these two equations are solved by iteration. The cubic phase is stable for $\epsilon > 0$, that is, below the critical pressure
\begin{equation}
\label{eq:Pc}
P_c(T) = \epsilon_0 P_0 + \chi T + \tilde P(T)\big|_{\epsilon=0} .
\end{equation}
The same theory gives the expansion of the Sc--F bond, $\Delta_b = \tilde P/(3B_b)$ at $P = 0$~\cite{TkachenkoZaliznyak_PRB2021}.

\emph{Data.} The measured isotherms shown in Figs.~\ref{Fig:PVT}(a),(b) and \ref{Fig:globalfit}(a) [from Fig.~2(b) of Wei \emph{et~al.}~\cite{Wei_etal_Dove_PRL2020} and Fig.~5(a) of Morelock \emph{et~al.}~\cite{Morelock_JAP2013}] and the RUM simulations shown in Fig.~\ref{Fig:PVT}(a) [from Fig.~2(a) of Ref.~\onlinecite{Wei_etal_Dove_PRL2020}] were extracted from the vector graphics of the published figures: the centers of the plotted symbols were taken from the PDF drawing commands and converted to $V$ and $P$ using the axis ticks. We also extracted the published Birch-Murnaghan parameters and their error bars from Fig.~4 of Ref.~\onlinecite{Wei_etal_Dove_PRL2020} and the fluorine displacement parameter $U_{11}$ shown in Fig.~\ref{Fig:PVT}(c) from Fig.~5 of the same reference. A repeat extraction reproduced the coordinates of all 101 measured points and 1461 RUM simulation points of Wei \emph{et~al.} within $10^{-4}$~\AA$^3$ in volume and $10^{-4}$~GPa in pressure. The Birch-Murnaghan fits to the extracted Wei isotherms (Sec.~\ref{Sec:BM}), shown in Fig.~\ref{Fig:Btheory}(a),(b) and tabulated in Table~\ref{tab:BM}, reproduce the published $B_0$, $B'_{BM}$, and their error bars. The ambient-pressure lattice and Sc--F bond expansions are shown together in Fig.~\ref{Fig:globalfit}(b). The lattice parameters were obtained by Rietveld refinement of neutron and x-ray powder diffraction data~\cite{Greve_JACS2010,Wendt_2019}, put on a common scale using measurements at overlapping temperatures, and normalized by $a_0$ [Fig.~\ref{Fig:structure_NTE}(e)]. The Sc--F bond lengths were obtained from the nearest-neighbor peak of the neutron pair distribution function~\cite{Wendt_2019}. The relative bond expansion and its error bars were digitized from Fig.~3(b) of Ref.~\onlinecite{TkachenkoZaliznyak_PRB2021}. The global fit combines 609 points from the $a(T)/a_0$ data, 37 bond-expansion points, 83 Wei isotherm points at $T = 55$, 80, 120, 150, and 180~K, 47 Morelock isotherm points at $T = 298$, 343, 388, 433, 478, and 523~K and pressures up to 0.27~GPa (with the volumes divided by the refined $V$ scale factor $0.99759(3)$ to bring them onto the Wei volume scale), and the room-temperature bulk modulus $57(3)$~GPa [diamond in Fig.~\ref{Fig:Btheory}(a)] obtained by Greve \emph{et~al.} from high-pressure x-ray diffraction~\cite{Greve_JACS2010}. The measured $(P,T)$ points are shown in Fig.~\ref{Fig:globalfit}(c). The Wei isotherm at 240~K (18 points) is treated as a statistical outlier for the reasons given below and is excluded from the final global fit.

\emph{Procedure.} We minimize $\chi^2 = \sum_i (y_i^{\rm calc} - y_i)^2/\sigma_i^2$, where $y_i$ denotes a measured value of $a/a_0$, the relative bond expansion, the pressure at the measured volume $V_i$ and temperature $T_i$ for the isotherms, or the bulk modulus at 295~K. The uncertainties used in the fit are $\sigma = 8\cdot10^{-5}$ for $a/a_0$, the published error bars for the bond, $\sigma_P = 0.0146$~GPa for the isotherms of Ref.~\onlinecite{Wei_etal_Dove_PRL2020} and $0.005$~GPa for those of Ref.~\onlinecite{Morelock_JAP2013} (close to the rms deviations of the fit, so that each data set enters with $\chi^2$ per point close to one), and 3~GPa for the bulk modulus. The parameters that control the soft-mode spectrum and the phase diagram are fixed at their established values~\cite{TkachenkoZaliznyak_PRB2021} ($\epsilon_0 = 0.006$, $u_0 = 1.00$~\AA\ [$\chi^{-1} = 4r_0u_0^2/k_B = 583$~K/GPa], $\lambda_+ = 4.3$, $\lambda_- = 0.005$, and $\hbar\omega_{\mathrm{L}} = 56$~meV), for which the calculated and measured phonon dispersions are in good agreement (Fig.~\ref{Fig:ScF3phonons}). Six parameters are refined: the effective charge, $\tilde e$, the bond-stretching modulus, $B_b$, the Gr\"uneisen parameter of the bond-stretching modes, $\Gamma$, the reference volume at zero temperature and pressure, $V_0$, the offset of the bond expansion, and the volume scale factor of Ref.~\onlinecite{Morelock_JAP2013}.

\emph{Results.} Table~\ref{tab:errors} lists the global-fit parameters and their uncertainties. The CFN curves in Fig.~\ref{Fig:globalfit} were calculated using these parameters, with the bond-expansion offset set to zero in panel~(b) because its fitted value is consistent with zero. The reduced $\chi^2$ is 0.92 for 777 points and six fitted parameters. The $\chi^2$ per point is 0.96 for the 609 lattice-expansion points, 0.40 for the 37 bond-expansion points, 0.73 for the 83 Wei isotherm points, 0.90 for the 47 Morelock isotherm points, and 3.14 for the single bulk-modulus point. The rms deviation in $a/a_0$ is $7.8\cdot10^{-5}$. The rms pressure deviations are 0.0125~GPa for the fitted Wei isotherms [0.018~\AA$^3$ (0.03\%) in volume] and 0.0049~GPa for the Morelock isotherms. A fit to the lattice-expansion data of Fig.~\ref{Fig:structure_NTE}(e) alone with $B_b$ fixed at the DFT value of 89~GPa gives $\tilde e = 0.7892(7)e$ and $\Gamma = 1.023(3)$ (statistical errors), consistent with the global fit. The expansion data constrain $\tilde e$ and the thermal response governed by $\Gamma/B_b$. The isotherms and the bulk modulus constrain the elastic response, allowing $\Gamma$ and $B_b$ to be refined separately, and the absolute isotherm volumes constrain $V_0$. The global-fit parameters give $r_0 = 2.0136$~\AA, $P_0 = 10.93$~GPa, and $\hbar\omega_0 = 15.55$~meV. Using these fitted parameters, the bulk modulus, $B = -\partial P/\partial\ln V$, and its pressure derivative are obtained by numerical differentiation of Eq.~\eqref{eq:eos_V}. Their values at $P=0$ are shown in Fig.~\ref{Fig:Btheory}(a),(b), and $B$ at the measured temperatures is tabulated in Table~\ref{tab:BM}.

\emph{Transverse phonon dispersion.} The phonon dispersion measured along high-symmetry directions constrains the anisotropy of the low-energy branch [Eq.~\eqref{12} of the main text]. Figures~\ref{Fig:ScF3phonons}(a),(b) compare CFN spectra calculated following Ref.~\onlinecite{TkachenkoZaliznyak_PRB2021} with the inelastic x-ray scattering measurements of Handunkanda \emph{et~al.}~\cite{Handunkanda_PRB2015}. With the global-fit parameters, $\epsilon$ from Eq.~\eqref{eq:epsilon} gives an $R$-point gap $\hbar\omega_0\sqrt{\epsilon}=4.24$~meV at 300~K and ambient pressure, compared with about 3.5~meV reported in that work.

\emph{Uncertainties of the parameters.} The statistical errors in Table~\ref{tab:errors} assume independent data points and are evaluated at the fixed parameter values given above. The largest correlation is between $\Gamma$ and $B_b$ (0.96). To assess the sensitivity to the fit inputs, we repeated the fit with one change at a time. For the fixed parameters we used the measured phase-boundary slope $\chi^{-1}=525$~K/GPa~\cite{Greve_JACS2010,Handunkanda_PRB2015}, or varied $\epsilon_0$ to 0.005 or 0.007, $\lambda_-$ to 0.0025 or 0.01, $\lambda_+$ to 4.0 or 4.6, or $\hbar\omega_{\mathrm{L}}$ to 50 or 62~meV. We also used each of the two lattice-expansion data sets in Fig.~\ref{Fig:structure_NTE}(e) separately, doubled or halved the weight of either the Wei or the Morelock isotherms, or omitted the Greve bulk modulus. Table~\ref{tab:errors} gives the resulting rms shifts and ranges for the fitted parameters and the calculated bulk modulus at 295~K. The calculated $P_c(300~\mathrm{K})$ stays between 0.79 and 0.86~GPa. At 55 and 240~K, the calculated $B'_{BM}$ has propagated $1\sigma$ errors of 1.9 and 0.4 and rms shifts of 16 and 2, with ranges of $-203$ to $-138$ and $-46$ to $-39$, respectively. The larger sensitivity at 55~K reflects the proximity of the highest measured pressure to the calculated stability limit, just 0.011~GPa above it.

\emph{Phonon pressure in the gap parameter.} The bond expansion tests the phonon pressure, $\tilde P$, in Eq.~\eqref{eq:epsilon}. With only the transverse-phonon pressure $\tilde P_u$ [cf. Eq.~\eqref{eq:kappa_linear1}], or with no phonon pressure in $\epsilon$, the fit requires $\Gamma=1.6$ and 2.1, respectively. The reduced $\chi^2$ is 0.89 and 0.98, respectively, for the same 777 points, while the $\chi^2$ per point for the 37 bond-expansion points rises from 0.40 to 1.07 and 1.66. Without $\tilde P$, the rms pressure deviation for the fitted Wei isotherms rises to 0.016~GPa, and five measured points in the cubic phase lie beyond the calculated stability limit.

\emph{The isotherm at 240~K.} The Birch-Murnaghan fit to the Wei isotherm at 240~K gives $B_0=81.2(1.2)$~GPa, above the measured range of 56 to 76~GPa at the other temperatures (Table~\ref{tab:BM}) and inconsistent with the temperature dependence in Fig.~\ref{Fig:Btheory}(a). The final global fit gives an rms pressure deviation of 0.035~GPa for this isotherm. Including it reduces that deviation to 0.031~GPa and gives a reduced $\chi^2$ of 1.01 for 795 points. In that fit, the $\chi^2$ per point is 4.6 for the 18 points at 240~K and 0.71 for the 83 points of the other five Wei isotherms. Including the isotherm also shifts $\Gamma$ to 1.052(13), increases the $\chi^2$ per point for the 47 Morelock points from 0.90 to 1.06, raises the calculated bulk modulus at 295~K to 63.8~GPa, farther from the measured value, and shifts the calculated $B'_{BM}$ at 55~K to $-168$. With the 240~K isotherm excluded, refits omitting each of the remaining five Wei isotherms in turn gave $\chi^2$ per point of 0.96, 0.73, 0.65, 0.63, and 1.86 for the omitted isotherms at 55, 80, 120, 150, and 180~K, respectively. The corresponding value for the 240~K isotherm is 5.74, identifying it as the outlier.

\subsection{Fluorine transverse displacement}
\label{Sec:U11}
The mean-squared displacement of an F ion along one of the two directions transverse to the Sc--F bond is $U_{11} = \langle{\bm u}_{n\nu}^2\rangle/2 = r_0^2|\Delta|$, see Eq.~\eqref{Delta}. With the expansion of Eq.~\eqref{eq:Delta1} described above,
\begin{align}
\label{eq:U11}
U_{11} &= r_0^2\Delta_0 + r_0^2\Delta(T,P), \\
r_0^2\Delta(T,P) &= \frac{2k_BT r_0^3}{\tilde e^2\lambda_+}\ln\!\left[\frac{2k_BT(1-e^{-\hbar\omega_+/{k_BT}})}{\hbar\omega_0(\sqrt{\epsilon}+\sqrt{\epsilon+2\lambda_-})}\right] , \nonumber
\end{align}
where $r_0^2\Delta_0 = r_0^3\hbar\omega_+/(\tilde e^2\lambda_+) \approx 0.006$~\AA$^2$ is the nearly constant zero-point contribution and $r_0^2\Delta(T,P)$ is the same logarithmic term that enters Eq.~\eqref{eq:eos_V}. In Fig.~\ref{Fig:PVT}(c) of the main text, the data of Ref.~\onlinecite{Wei_etal_Dove_PRL2020} (Fig.~5 there; 101 points with their error bars) are compared with $U_{11}^{(0)} + A r_0^2\Delta(T,P)$, where $\Delta(T,P)$ is evaluated with the parameters of the global fit and the two constants are obtained from a weighted linear least-squares fit to the measured values: $U_{11}^{(0)} = 4.3(1.3)\cdot10^{-4}$~\AA$^2$ and $A = 0.835(16)$ (one standard deviation from the covariance matrix), with a reduced $\chi^2 = 1.01$ for 99 degrees of freedom. The offset and scale factor account empirically for the uncertain baseline and absolute scale of the $U_{11}$ values reported by Wei \emph{et~al.}~\cite{Wei_etal_Dove_PRL2020}, whose refinement did not account for beam attenuation~\cite{Zaliznyak_PRLComment2021}. As reported, their ambient-pressure values disagree with those of Greve \emph{et~al.} and Wendt \emph{et~al.}~\cite{Greve_JACS2010,Wendt_2019} and at low temperatures fall below the expected zero-point contribution~\cite{Zaliznyak_PRLComment2021}. With the equation-of-state parameters fixed at their global-fit values, the comparison in Fig.~\ref{Fig:PVT}(c) tests the pressure and temperature dependence of $U_{11}$.

\subsection{Phase diagram}
\label{Sec:Phase}
The limit of stability of the cubic phase, Eq.~\eqref{eq:Pc}, is shown in Fig.~\ref{Fig:globalfit}(c). The CFN theory predicts a nonlinear $(P,T)$ boundary of the cubic phase, distinct from straight-line approximations such as the guide shown in Fig.~2 of Ref.~\onlinecite{Greve_JACS2010}. At this boundary the energy of the softest floppy phonon on the $M$--$R$ branch vanishes at $R$ [Fig.~\ref{Fig:ScF3phonons}(d)], signaling a structural instability in which a rotating breathing mode (RBM) described in Ref.~\onlinecite{TkachenkoZaliznyak_PRB2021} freezes in. Equal rotation components about all three cubic axes give a tilt about a cubic body diagonal and the rhombohedral structure reported for ScF$_3$ by Greve \emph{et~al.}~\cite{Greve_JACS2010}, while two equal components can give an orthorhombic distortion. The relative energies of these frozen distortions and therefore the structure of the distorted phase remain undetermined within the present CFN calculation.

In the present calculation, the isotherms are obtained by solving the coupled equations for $\epsilon$ and $\tilde P$, Eqs.~\eqref{eq:epsilon} and \eqref{P_tilde}, self-consistently by iteration. In our earlier treatment~\cite{TkachenkoZaliznyak_PRB2021}, we truncated the iterative sequence at the first iteration, treating the phonon pressure as a first-order correction to the strain [Eq.~(C4)]. At the stability limit, $\epsilon=0$ sets $\omega_+=\omega_0\sqrt{\lambda_+}$. The nonlinear temperature dependence of the phonon pressure evaluated at this cutoff gives the curvature of $P_c(T)$ in Eq.~\eqref{eq:Pc}, an important feature missed in the approximation of Ref.~\cite{TkachenkoZaliznyak_PRB2021}.

For the parameters of the global fit, $P_c = 0.066$~GPa at $T \to 0$ and $P_c = 0.163$, 0.213, 0.300, 0.373, 0.452, and 0.625~GPa at $T = 55$, 80, 120, 150, 180, and 240~K, respectively. At each of these temperatures, $P_c$ is above the highest pressure at which the cubic phase was measured in Ref.~\onlinecite{Wei_etal_Dove_PRL2020}, by 0.01 to 0.13~GPa, so that all measured points are in the stability range of the cubic phase. At the highest measured pressures of the Wei isotherms, $B_b/B_u = 1.77$, 2.43, 1.42, 3.25, 2.70, and 1.68 at $T = 55$, 80, 120, 150, 180, and 240~K, respectively. As $B_u$ decreases near the stability limit, $B_b/B_u$ grows and the bulk modulus $B = B_b/(1+B_b/B_u)$ decreases. The isotherms of Ref.~\onlinecite{Morelock_JAP2013} lie far from the boundary ($P_c = 0.81$, 1.10, and 1.56~GPa at 298, 388, and 523~K, against measured pressures up to 0.27~GPa), which is why they are nearly straight.

\begin{table*}[!t]
\color{\corrcolor}
\caption{\corr{Bulk moduli (in GPa) and third-order Birch--Murnaghan analysis of the isotherms, Eq.~\eqref{eq:BM3}. Experiment: fits to the entire measured isotherms of Refs.~\onlinecite{Wei_etal_Dove_PRL2020} (55--240~K) and \onlinecite{Morelock_JAP2013} (298--523~K) by the procedure of Ref.~\onlinecite{Wei_etal_Dove_PRL2020}, with standard errors from the covariance matrix. CFN: $B$ at $P=0$ calculated directly from Eq.~\eqref{eq:eos_V} with the parameters of the global fit, and $B_0$ and $B'_{BM}$ from the same Birch--Murnaghan analysis of the CFN isotherms at the measured pressures. RUM: the same analysis of the molecular dynamics results of Ref.~\onlinecite{Wei_etal_Dove_PRL2020}. Savitzky--Golay: $B$ at the highest measured pressure, $P_{\max}$, of each Wei isotherm [Fig.~\ref{Fig:Btheory}(c)], with its $1\sigma$ uncertainty propagated from independent uncertainties in $P$ and $V$ given by the symbol radii in Fig.~2(b) of Ref.~\onlinecite{Wei_etal_Dove_PRL2020}.}}
\label{tab:BM}
\begin{ruledtabular}
\begin{tabular}{cccccccc}
 & \multicolumn{2}{c}{Experiment} & \multicolumn{3}{c}{CFN} & RUM & Savitzky--Golay \\
$T$ (K) & $B_0$ & $B'_{BM}$ & $B(0)$ & $B_0$ & $B'_{BM}$ & $B'_{BM}$ & $B(P_{\max})$ \\
\hline
55 & 76.0(3.0) & $-216(21)$ & 67.6 & 71.7 & $-163$ & $-26$ & 15.5(19.5) \\
80 & 70.4(3.4) & $-139(19)$ & 64.9 & 69.0 & $-132$ & $-31$ & 10.0(16.4) \\
120 & 72.5(1.8) & $-88(11)$ & 62.8 & 64.8 & $-85$ & $-30$ & 30.5(27.0) \\
150 & 65.4(2.5) & $-57(9)$ & 62.1 & 65.8 & $-78$ & $-29$ & 26.7(11.8) \\
180 & 71.1(2.3) & $-61(7)$ & 61.9 & 65.5 & $-64$ & $-27$ & 30.8(9.8) \\
240 & 81.2(1.2) & $-52(3)$ & 62.0 & 64.1 & $-43$ & $-24$ & 44.7(11.9) \\
298 & 64.6(2.0) & $-28(12)$ & 62.3 & 62.6 & $-26$ & --- & --- \\
343 & 61.7(1.4) & $-11(8)$ & 62.6 & 62.8 & $-22$ & --- & --- \\
388 & 61.9(1.4) & $-12(8)$ & 62.9 & 63.1 & $-19$ & --- & --- \\
433 & 62.3(1.0) & $-13(6)$ & 63.2 & 63.3 & $-16$ & --- & --- \\
478 & 59.7(1.6) & $0(12)$ & 63.4 & 63.5 & $-14$ & --- & --- \\
523 & 56.0(2.9) & $+32(23)$ & 63.6 & 63.7 & $-13$ & --- & --- \\
\end{tabular}
\end{ruledtabular}
\end{table*}

At low temperature the slope of the boundary is $dT_c/dP = \chi^{-1} = 583$~K/GPa, close to the measured value, $\approx 525$~K/GPa~\cite{Greve_JACS2010,Handunkanda_PRB2015}. At higher temperatures the boundary bends down due to the phonon pressure in Eq.~\eqref{eq:Pc} and $P_c$ increases faster, to 0.81~GPa at 300~K, whereas the distorted rhombohedral phase is reported at ambient temperature above $\approx 0.7$~GPa~\cite{Wei_etal_Dove_PRL2020}. Corrections to $\epsilon$ that are nonlinear in $T$ and $P$ could contribute to this difference. Equation~\eqref{eq:epsilon} is the leading-order result: the term $\chi T$ follows from Eq.~\eqref{eq:kappa_T} when $\langle{\bm u}_{n\nu}^2\rangle$ is neglected compared with $u_0^2$, and $\kappa$ is taken from Eq.~\eqref{eq:kappa_Ptilde} to linear order in strain. Near the phase boundary at ambient temperature the linear strain reaches about 1\%, while $\epsilon < 0.08$, so such corrections may be nonnegligible.

\subsection{Bulk modulus and Birch-Murnaghan analysis of the isotherms}
\label{Sec:BM}
In Ref.~\onlinecite{Wei_etal_Dove_PRL2020} the pressure-induced softening is quantified by fitting each measured isotherm to the third-order Birch-Murnaghan equation of state,
\begin{equation}
\label{eq:BM3}
P = \frac{3B_0}{2}\left(x^7 - x^5\right)\left[1 + \frac{3}{4}\left(B'_{BM}-4\right)\left(x^2-1\right)\right] ,
\end{equation}
where $x = (V_{BM}/V)^{1/3}$ and $V_{BM}$, $B_0$, and $B'_{BM}$ are the fitted parameters. We repeated this analysis: Eq.~\eqref{eq:BM3} is fitted to all measured points of an isotherm by least squares, minimizing the deviations in $P$ with equal weights, and the standard errors of the parameters are taken from the covariance matrix scaled by the variance of the residuals. This reproduces the values published in Ref.~\onlinecite{Wei_etal_Dove_PRL2020} within 0.07~GPa in $B_0$ and 0.5 in $B'_{BM}$, and their error bars within 1\%. (Minimizing the deviations in $V$ instead changes $B_0$ by up to 8~GPa and $B'_{BM}$ by up to 40.) The same procedure is applied to the isotherms of Ref.~\onlinecite{Morelock_JAP2013}, to Eq.~\eqref{eq:eos_V} evaluated at the measured pressures, and to the molecular dynamics results for the RUM model (Fig.~2(a) of Ref.~\onlinecite{Wei_etal_Dove_PRL2020}, where the lowest temperature is 50~K), for which it gives $B'_{BM}$ between $-24$ and $-31$ and $B_0$ decreasing from 53~GPa at 50~K to 41~GPa at 240~K, well below the measured values. The results are listed in Table~\ref{tab:BM} and shown in Figs.~\ref{Fig:Btheory}(a) and \ref{Fig:Btheory}(b) of the main text.

Because the phenomenological BM equation of state [Eq.~\eqref{eq:BM3}] has a different functional form from that derived in CFN theory [Eq.~\eqref{eq:eos_V}] and the bulk modulus of ScF$_3$ varies strongly within the measured pressure range, $B_0$ and $B'_{BM}$ of such fits are not $B$ and $\partial B/\partial P$ at $P = 0$: for the CFN isotherm at 55~K, $B = 67.6$~GPa and $\partial B/\partial P = -80$ at $P = 0$, whereas its Birch-Murnaghan fit gives $B_0 = 71.7$~GPa and $B'_{BM} = -163$. Theory and experiment are therefore compared through quantities obtained by the same analysis.

\emph{Comparison.} In units of the standard error of the measured value, the measured $B'_{BM}$ differs from the calculated one by $-2.6$, $-0.4$, $-0.3$, $+2.2$, and $+0.6$ at $T = 55$, 80, 120, 150, and 180~K, and by $-2.7$ at 240~K, where the isotherm was excluded from the global CFN fit; the theory gives three quarters of the softening at 55~K. For the isotherms of Ref.~\onlinecite{Morelock_JAP2013}, which are straight within their accuracy, $B'_{BM}$ has standard errors of 6 to 23 and agrees with the calculated values within 2.0 standard errors. The measured $B_0$ differs from the calculated one by $+1.4$, $+0.4$, $+4.2$, $-0.2$, and $+2.4$ standard errors at 55 to 180~K, by 1.0 standard error or less between 298 and 433~K, and by $-2.3$ and $-2.6$ at 478 and 523~K, the two isotherms with seven points; the outlier at 240~K lies 17~GPa (14 standard errors) above the calculation.

\emph{Other estimates of the uncertainties.} The standard errors above do not include the sensitivity of the fits to individual points and to the form of the equation of state. A delete-one jackknife, combined in quadrature with half of the range obtained with the third-order Birch-Murnaghan, Vinet, and natural-strain (Poirier--Tarantola) equations of state, gives uncertainties of $B'_{BM}$ of 52, 65, 24, 25, 13, and 7 at $T = 55$, 80, 120, 150, 180, and 240~K; with these, all calculated values lie within 1.3 standard deviations of the measured ones.

\emph{Bulk modulus at $P = 0$.} Near $P_c$, the bulk modulus calculated from CFN theory exhibits mean-field-like critical softening, $B \propto \sqrt{P_c-P}$, which the phenomenological BM equation [Eq.~\eqref{eq:BM3}] does not follow. Consequently, the points near $P_c$ push the fitted $B_0$ above the bulk modulus at $P = 0$ by 2 to 4~GPa for the CFN isotherms at the pressures of Ref.~\onlinecite{Wei_etal_Dove_PRL2020} (Table~\ref{tab:BM}). Restricting the fits to the points with $P \le 0.8\,P_c(T)$, which removes 1 to 4 points from each of these isotherms, reduces this bias to about 2~GPa and gives $B_0 = 66(11)$, 57(15), 70(2), 59(8), and 67(5)~GPa at $T = 55$, 80, 120, 150, and 180~K (uncertainties from the jackknife and the spread of the equations of state), against the calculated $B$ at $P = 0$ of 68, 65, 63, 62, and 62~GPa.

\emph{Temperature dependence of the calculated $B'_{BM}$.} In the CFN theory, the bulk modulus along an isotherm decreases slowly at low pressure and then approaches zero as $\sqrt{P_c - P}$ near the critical pressure $P_c$ [Eq.~\eqref{eq:Bu} and Fig.~\ref{Fig:Btheory}(c) of the main text]. Equation~\eqref{eq:BM3}, fitted over the whole measured range, averages the slow initial decrease and the steep final drop into one slope, so that $B'_{BM}$ depends on how close the highest measured pressure comes to $P_c(T)$: $P_c - P_{\max} = 0.011$, 0.013, 0.060, 0.023, 0.042, and 0.125~GPa at $T = 55$, 80, 120, 150, 180, and 240~K. At 120~K, where the measurements stop farther from the limit of stability than at the neighboring temperatures, the calculated $B'_{BM} = -85$ is close to the value at 150~K, $-78$, whereas the local derivative at $P = 0$ changes smoothly, from $-80$ at 55~K to $-28$ at 240~K. Thus, the calculated and measured values of $B'_{BM}$, obtained by the same analysis and shown in Fig.~\ref{Fig:Btheory}(b), are both sensitive to the pressure range of the measured isotherm.

\emph{Bulk modulus along the isotherms.} We obtained the experimental $B$ by seven-point quadratic Savitzky--Golay differentiation of the Wei isotherms. The points on each isotherm were ordered by pressure. To estimate $B$ at $x_i=\ln V_i$, we fitted a quadratic in $x-x_i$, where $x=\ln V$, to the pressures of seven consecutive points and took $B$ as minus its linear coefficient. We centered the window on point $i$ where possible and shifted it at the ends of the isotherm to retain seven points. The resulting bulk moduli are plotted as circles at the original measured pressures in Fig.~\ref{Fig:Btheory}(c) of the main text. The squares at $P=0$ show the separate Birch--Murnaghan $B_0$ values and their fit uncertainties from Table~\ref{tab:BM}.

To propagate the uncertainties, we generated 120,000 Monte Carlo realizations for each isotherm, perturbing the measured pressures and volumes independently with Gaussian standard deviations of $\sigma_P=6.26$~MPa and $\sigma_V=0.00886$~\AA$^3$, the marker radii in Fig.~2(b) of Ref.~\onlinecite{Wei_etal_Dove_PRL2020}. We repeated the local fit in each realization with the same window indices and evaluated its derivative at that realization's $V_i$. The error bars give the standard deviations of the Monte Carlo estimates, which range from 3.3 to 37.7~GPa. Estimates from overlapping windows are correlated.

At the highest measured pressures, the Savitzky--Golay moduli in Table~\ref{tab:BM} agree with the calculated $B$ within one propagated standard deviation at 55--180~K. At 240~K, the isotherm excluded from the global CFN fit, the moduli lie 11 to 16~GPa above the CFN curve. The direct comparison of the measured and calculated isotherms is shown in Fig.~\ref{Fig:PVT}(b) of the main text.

\end{corrblock}

\end{document}